\documentclass[aps,pra,reprint,superscriptaddress,nofootinbib,longbibliography,floatfix]{revtex4-2}
\usepackage{amsmath,amssymb,amsfonts}
\usepackage{physics}
\usepackage{graphicx}
\usepackage[normalem]{ulem}
\usepackage{booktabs}
\usepackage{mathtools}
\usepackage{bm}
\usepackage{mathrsfs}
\usepackage{dsfont}
\usepackage[caption=false]{subfig}
\usepackage[english]{babel}
\usepackage{xcolor}
\usepackage{hyperref}
\hypersetup{colorlinks=true,linkcolor=blue,citecolor=blue}
\usepackage{multirow}

\IfFileExists{todonotes.sty}{%
  \usepackage[colorinlistoftodos,textsize=footnotesize]{todonotes}%
  \presetkeys{todonotes}{inline}{}%
}{%
}

\newcommand{\id}{\mathds{1}}              
\newcommand{\Ninv}{\mathcal{N}_{\mathrm{inv}}}
\newcommand{\rhoinv}{\rho_{\mathrm{inv}}}
\newcommand{\tauppt}{\tau_{\mathrm{PPT}}}

\usepackage{amsthm}

\newtheorem{corollary}{Corollary}
\newtheorem{proposition}{Proposition}
\theoremstyle{definition}

\theoremstyle{remark}

\theoremstyle{plain}

\begin{document}

\title{Symmetry-protected entanglement in quantum registers: global versus independent local Markovian noise}

\author{Nunzia Cerrato}\email{nunzia.cerrato@sns.it}
\affiliation{Scuola Normale Superiore, 56126 Pisa, Italy} 

\author{Vasco Cavina}
\affiliation{Scuola Normale Superiore, 56126 Pisa, Italy} 

\author{Ashkan Abedi}
\affiliation{Planckian srl, I-56127 Pisa, Italy}

\author{Vittorio Giovannetti}
\affiliation{Scuola Normale Superiore, NEST, and Istituto Nanoscienze-CNR, 56126 Pisa, Italy}

\author{Dario De Santis}
\affiliation{Scuola Normale Superiore, 56126 Pisa, Italy}

\begin{abstract}
We study how the spatial correlation structure of Markovian noise affects the entanglement stored in a quantum register composed of $N$ Bell pairs, comparing independent local noise with collective, global noise of equal total strength. It is known that, under global noise, the entanglement survives in symmetry-protected stationary states. We derive an exact, closed-form expression for the asymptotic negativity as a function of $N$, in terms of the multiplicities of the irreducible representations of $SU(2)$. This symmetry-protected manifold is, however, fragile: any nonzero admixture of independent single-qubit noise restores a finite positive partial transpose (PPT) time, and makes the manifold metastable when the admixture is small. When a small fraction $\lambda$ of the noise is local, this time is inversely proportional to $\lambda$. Moreover, for disordered dephasing rates its dependence on $\lambda$ is non-monotonic for large $\lambda$, as the purely local limit is dominated by the longest-lived qubit.  
\end{abstract}

\maketitle

\section{Introduction}

The preservation and distribution of entanglement across composite quantum systems represents a cornerstone for the realization of large-scale quantum communication networks, quantum computation, and efficient quantum memories \cite{YuEberly2009,Terhal2015}. In such architectures, the ability to store quantum information over extended periods of time is limited by the inevitable interaction of the system with its environment, which leads to decoherence and can cause entanglement to vanish in finite time, a phenomenon known as entanglement sudden death \cite{YuEberly2003,Almeida2007,QianEberly2012}. 

In typical local models, quantum computation is performed by driving the quantum register locally, with each qubit controlled by a dedicated line. Nevertheless, there are alternative strategies that drive the quantum register globally, affecting all qubits, or a subset of them, at the same time \cite{Menta_2025, Menta_2026, lloyd2014}. Naturally, together with the type of control that we apply to the target qubits, there is an associated inevitable source of noise that acts on the same register, which can therefore be either local or global. Understanding how such noises degrade the stored quantum information is crucial for the design of robust quantum error correction codes and for the development of more resilient quantum hardware \cite{Terhal2015,TsengChen2025}.

In this work, we investigate the resilience of a quantum register under the action of a combination of local and global noise.
To study the degradation of entanglement, which we quantify through the negativity, we assume that the register consists of a parallel array of $N$ Bell pairs and that the noise acts only on one of the qubits of each Bell pair. In this way, if we call $S$ the collection of the qubits undergoing the effects of noise and $S'$ the rest of the qubits, the entanglement between $S$ and $S'$ will be degraded by the effects of the noise.
This configuration is fundamental for protocols such as entanglement-based quantum key distribution \cite{Ekert1991,BennettBrassardMermin1992,Ribordy2000} and quantum repeaters \cite{BriegelDurCiracZoller1998,DurBriegelCiracZoller1999,AzumaEtAl2023}.

\begin{figure}[t]
    \centering
    \includegraphics[width=\columnwidth]{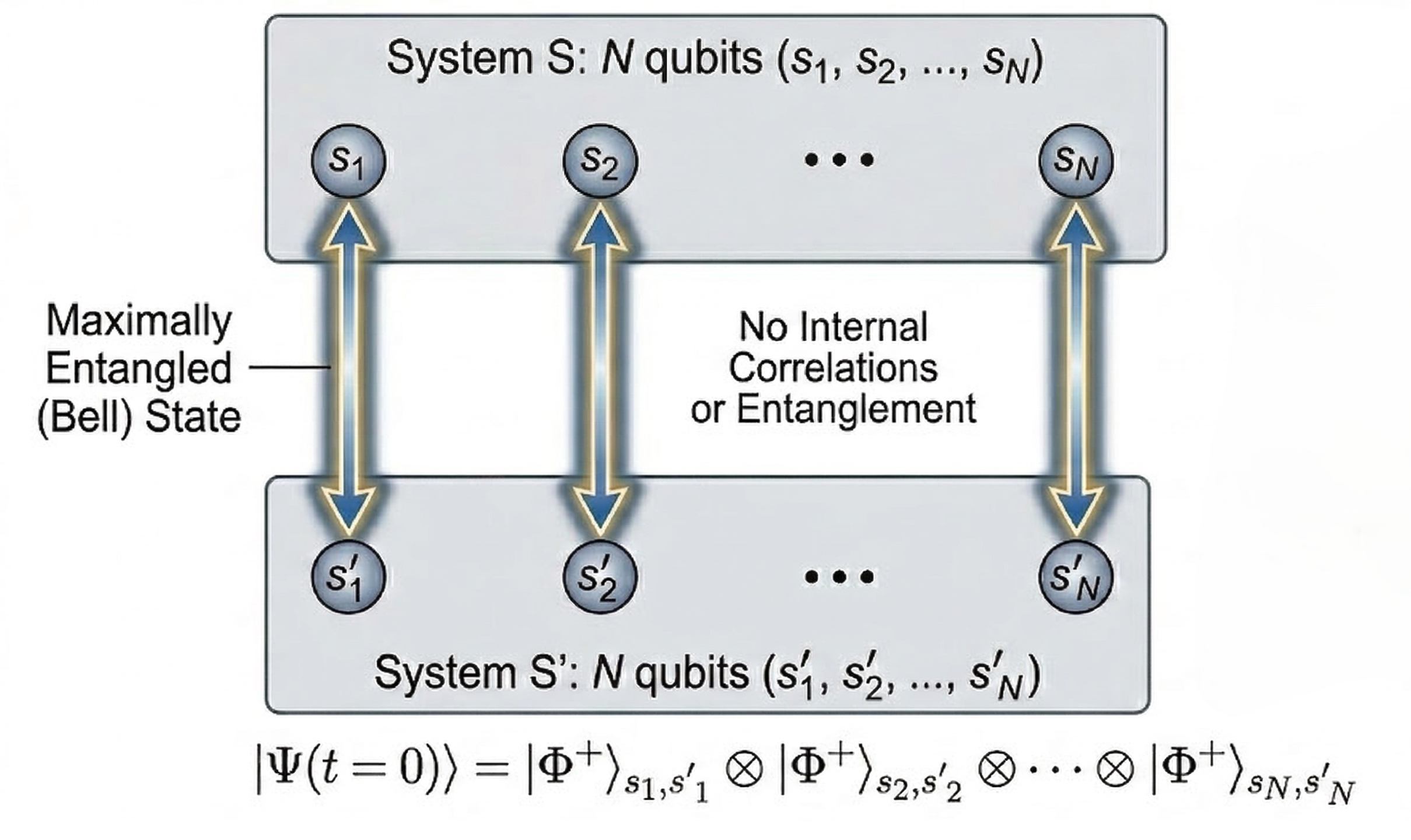}
    \caption{Initial configuration of the composite system, consisting of two $N$-qubit registers, $S$ and $S'$. Vertical arrows indicate that each pair $(s_n,s'_n)$ is prepared in the maximally entangled Bell state $|\Phi^+\rangle$. The absence of horizontal links indicates the lack of correlations within either register at $t=0$. The initial global state is a product of $N$ Bell pairs.}
    \label{fig:composite_memory}
\end{figure}

Specifically, we analyze two different physical scenarios, namely independent local noise (iLOC) and global noise (GLOB), and particularly their convex combination.
The dissipation of a quantum register under global decoherence has been studied extensively and has led to important milestones in quantum computation: such dynamics gives rise to decoherence-free subspaces \cite{ZanardiRasetti1997,LidarChuangWhaley1998}, and suggested ways to optimize encoding by exploiting this effect   \cite{KnillLaflammeViola2000,KempeBaconLidarWhaley2001,LidarWhaley2003}.
The dissipation under local noise has likewise been studied, displaying interesting effects due to the weaker correlations between the errors affecting different parts of the architecture \cite{CGDP,CSDPG2025}.

In this manuscript, we use the positive partial transpose time (PPT time), defined through the entanglement negativity, as a metric for entanglement persistence, and we quantify how these different noise structures impact the ``useful lifetime'' of the entangled pairs.
We derive a closed-form expression for the entanglement negativity of the GLOB stationary states, obtained through the evolution of $N$ Bell pairs for any $N$, with explicit values up to $N=8$.
As expected from the theory of decoherence-free subspaces and noiseless subsystems \cite{ZanardiRasetti1997,LidarChuangWhaley1998,KnillLaflammeViola2000,LidarWhaley2003}, entanglement survives for $N \geq 3$, owing to the existence of invariant subspaces protected by the symmetry of the collective noise.
When contaminating the global noise with a local component, i.e.\ acting incoherently on single qubits of $S$, we show via simulations that the protection is destroyed: in the presence of local contamination the invariant subspaces become metastable, and the initial relaxation towards them, induced by the global noise, is followed by a local relaxation on time scales of order $1/\lambda$, with $\lambda$ the weight of the local component.
Interestingly, for the chosen initial state the fraction of the initial entanglement that survives is not monotonic in $N$, and it is largest for $N=5$.
Finally, in the purely local limit the lifetime is set by the longest-lived qubit, which makes the dependence on $\lambda$ non-monotonic for disordered dephasing rates.

The work is organized as follows. Section~\ref{sec:setup} fixes the setup, the notation and the figure of merit, and introduces the master equation, the Hamiltonians and the noise models, together with the normalization that makes them comparable. Section~\ref{sec:stationary_main} studies the stationary states of the GLOB model and the closed form of their negativity.
Section~\ref{sec:numerical_validation} collects the numerical analysis: it studies the PPT time across the whole local--collective transition, examining in turn how it responds to the register size, to the Hamiltonian topology, and to the disorder of the rates sampled from a superconducting processor.
Section~\ref{sec:collective-metastability} interprets the $1/\lambda$ scaling of the lifetime in terms of the metastability of the collective stationary states.
Section~\ref{sec:conclusions} summarizes the results and lists the open questions.

\section{The model}\label{sec:setup}

We consider two registers, $S$ and $S'$, each composed of $N$ qubits (see Fig.~\ref{fig:composite_memory}), with total Hilbert space $\mathcal{H} = \mathcal{H}_S \otimes \mathcal{H}_{S'}$, where $\mathcal{H}_S = \mathcal{H}_{S'} = (\mathbb{C}^2)^{\otimes N}$. We denote the local Pauli operators acting on the $n$-th qubit $s_n$ of register $S$ by $\sigma_{n,j}$, with $j \in \{x,y,z\}$ and $n=1,\dots,N$.

The composite system $SS'$ is initialized in a product of $N$ Bell pairs, with each qubit $s_n \in S$ maximally entangled with its corresponding partner $s'_n \in S'$. The initial density matrix is
\begin{equation}\label{eq:initial_state}
\rho(0) = \bigotimes_{n=1}^N \rho_{s_n,s'_n}^{(0)}, \quad
\rho_{s_n,s'_n}^{(0)} =
|\Phi^+\rangle_{s_n,s'_n}\langle\Phi^+|,
\end{equation}
where $|\Phi^+\rangle = (|00\rangle + |11\rangle)/\sqrt{2}$. By construction, no initial correlations exist between qubits within either register.

We assume that register $S'$ is perfectly isolated, while register $S$ is subject to noise arising from two mechanisms. The first originates from fluctuations in external control lines. These lines carry the classical signals, such as microwave or radio-frequency pulses, used to implement quantum gates and state preparation. Although ideally deterministic, these signals exhibit residual fluctuations that can couple to the qubits and induce decoherence. In a globally controlled architecture, fluctuations in a shared control line can produce collective noise affecting all qubits coupled to that line. We additionally include a local mechanism arising from the coupling of each qubit to its own environment. The mathematical description of these mechanisms is introduced in Sec.~\ref{sec:model}.

To quantify the degradation of entanglement across the $S|S'$ bipartition, we adopt the entanglement negativity as our primary figure of merit \cite{Vidal}. For a bipartite state $\rho_{SS'}(t)$, the negativity is defined as
\begin{equation}\label{eq:negativity}
\mathcal{N}(\rho) =
\frac{\|\rho^{\Gamma_S}\|_1 - 1}{2},
\end{equation}
where $\rho^{\Gamma_S}$ denotes the partial transpose with respect to subsystem $S$, and $\|\cdot\|_1$ is the trace norm. Since $\rho^{\Gamma_S}$ is Hermitian, its trace norm is the sum of the absolute values of its eigenvalues. The negativity is directly related to the Peres--Horodecki criterion: a nonzero negativity implies that the state has a non-positive partial transpose (NPT) and is therefore entangled \cite{PPT_Peres}.

We are specifically interested in the PPT time, $\tauppt$, defined as the first time at which $\rho_{SS'}(t)$ becomes positive under partial transposition (PPT) \cite{Gatto,CGDP,CSDPG2025}:
\begin{equation}\label{eq:tau_ppt}
\tauppt =
\inf \{t > 0 : \rho^{\Gamma_S}(t) \ge 0\},
\end{equation}
with $\tauppt = \infty$ if the state remains NPT at every finite time. Because the subsequent dynamics acts only on $S$, the state remains PPT once this threshold is reached. Its negativity then vanishes, and Bell pairs can no longer be distilled from it by local operations and classical communication \cite{Horodecki1998,Eggeling2001}. However, PPT does not generally imply separability in the dimensions considered here. We therefore interpret $\tauppt$ as the lifetime of NPT entanglement between the registers. Our analysis focuses on how this lifetime changes as the noise varies from local to collective and how it depends on the number of qubits $N$.

\subsection{Dynamics and decoherence}\label{sec:model}
\label{subsec:noise_models}

We model the noise as classical Gaussian fluctuations coupled to the qubits along the three Pauli axes $j\in\{x,y,z\}$. We assume that fluctuations along different axes are uncorrelated and that their temporal correlations are sufficiently short to justify a white-noise description. 
For each axis $j$, the spatial correlations are specified by a real, symmetric, positive semidefinite $N\times N$ matrix $\mathbf{D}_j$, with entries $D_{jnn'}$.
Averaging over the fluctuations yields the Markovian master equation
(Appendix~\ref{app:master_equation}), where we set $\hbar=1$:
\begin{equation}\label{eq:master}
\begin{split}
\dot{\rho}(t) ={}&
-i\Big[H_0,\rho(t)\Big] \\
&-\sum_{j\in\{x,y,z\}}\sum_{n,n'=1}^{N}
D_{jnn'}
\Big[\sigma_{n,j},
\Big[\sigma_{n',j},\rho(t)\Big]\Big],
\end{split}
\end{equation}
where $\rho(t)$ is the state of $SS'$, and every operator acting on $S$ is implicitly tensored with $\id_{S'}$. The first term represents the Hamiltonian component of the dynamics, while the second is the dissipator $\mathcal L$ of the evolution. The positive semidefiniteness of the matrices $\mathbf{D}_j$ guarantees that Eq.~\eqref{eq:master} generates completely positive dynamics.

To investigate the role of the coupling topology induced by the coherent part of the dynamics, namely $H_0$, we consider: uniform $ZZ$ interactions with open boundary conditions (OBC), periodic boundary conditions (PBC), and a complete interaction graph (all-to-all): 
\begin{align}
H_{ZZ}^{\text{O}} &=
I\sum_{n=1}^{N-1}
\sigma_{n,z}\,\sigma_{n+1,z},
\label{eq:HZZ_OBC}\\
H_{ZZ}^{\text{P}} &=
I\sum_{n=1}^{N}
\sigma_{n,z}\,\sigma_{n+1,z}
\qquad (N+1\equiv1),
\label{eq:HZZ_PBC}\\
H_{ZZ}^{\text{ALL}} &=
I\sum_{n<n'}
\sigma_{n,z}\,\sigma_{n',z}.
\label{eq:HZZ_ALL}
\end{align}
Here, $I$ denotes the coupling strength.

The spatial structure of the noise is entirely encoded in the matrices $\mathbf{D}_j$.
We analyze two opposite scenarios: in the first the register undergoes collective, or global, noise (GLOB), while in the second it is subject to local and independent sources of dissipation (iLOC).
These two mechanisms correspond to two limiting correlation patterns. In the GLOB case, fluctuations along a given axis are fully correlated across the register, so that $D_{jnn'} = c_j$, with $c_j\geq0$. Defining the collective operators
$L_j = \sum_{n=1}^{N}\sigma_{n,j}$,
the corresponding dissipator is
\begin{equation}\label{eq:MGLOB}
\mathcal{L}_{\text{GLOB}}(\rho) =
-\sum_{j\in\{x,y,z\}}
c_j\Big[L_j,\Big[L_j,\rho\Big]\Big].
\end{equation}

In the iLOC case, each qubit couples to its own fluctuations, which are uncorrelated with those affecting the other qubits. In this case, $D_{jnn'} = \delta_{nn'}\,c_{jn}$, with $c_{jn}\geq0$, and the dissipator reads
\begin{equation}\label{eq:MLOC}
\mathcal{L}_{\text{iLOC}}(\rho) =
-\sum_{n=1}^{N}\sum_{j\in\{x,y,z\}}
c_{jn}\Big[\sigma_{n,j},
\Big[\sigma_{n,j},\rho\Big]\Big].
\end{equation}

To interpolate between these limits, we consider their convex combination, which we call the HOM (homogeneous mixture) model
\begin{equation}\label{eq:MHOM}
\mathcal{L}_{\text{HOM}}(\rho) =
\lambda\,\mathcal{L}_{\text{iLOC}}(\rho)
+(1-\lambda)\,\mathcal{L}_{\text{GLOB}}(\rho).
\end{equation}
This model describes situations in which local and global noise act together on the register. The parameter $\lambda\in[0,1]$ is the weight of the local component: $\lambda=0$ ($\lambda=1$) corresponds to the GLOB (iLOC) regime. For each model, the full dynamics therefore takes the form
$
\dot{\rho} =
-i[H_0,\rho]+\mathcal{L}_{\bullet}(\rho),$
where $\bullet\in\{\text{iLOC},\text{GLOB},\text{HOM}\}$.

A meaningful comparison between the noise models requires that they inject the same total amount of noise into the register, and differ only in how this noise is distributed. Following Ref.~\cite{CSDPG2025}, we measure the strength of a dissipator by the trace of its Kossakowski matrix $K$ (see Appendix~\ref{sec:comparing} for more details):
\begin{equation}\label{eq:traces}
\begin{split}
\Tr[K_{\text{iLOC}}] &= 2^{N+1} \sum_{n=1}^N \sum_{j\in\{x,y,z\}} c_{jn}, \\
\Tr[K_{\text{GLOB}}] &= 2^{N+1} N \sum_{j\in\{x,y,z\}} c_j .
\end{split}
\end{equation}
We impose $\Tr[K_{\text{iLOC}}] = \Tr[K_{\text{GLOB}}]=2^N$. Moreover, we require the GLOB noise components $c_j$ to have the same average direction of the iLOC noise components $c_{jn}$, namely
\begin{equation}\label{eq:equal_strength}
c_j = \frac{1}{N}\sum_{n=1}^N c_{jn}.
\end{equation}
Hence, the collective rate along each axis is the average of the local ones. Since the Kossakowski matrix of the HOM model is $K_{\text{HOM}} = \lambda K_{\text{iLOC}} + (1-\lambda)K_{\text{GLOB}}$, its trace is then independent of $\lambda$, and the whole interpolation takes place at fixed strength.

\section{Stationary states under global noise}\label{sec:stationary_main}

In this section we analyze the effect of iLOC and GLOB noise in terms of the residual entanglement observed in the evolved state, where the initialization corresponds to $N$ Bell pairs.

Under iLOC noise with $H_0=0$, each pair $(s_n,s'_n)$ evolves independently and, for the isotropic rates considered here, becomes PPT in a finite time, so that $\tauppt<\infty$.

Under GLOB noise, instead, part of the entanglement survives for $N\geq3$, and $\tauppt=\infty$.
Focusing on the GLOB case, let $H_0=0$ and $c_j=c$ for all $j$. A state $\rho_{ss}$ of $SS'$ is stationary, namely $\mathcal{L}_{\text{GLOB}}(\rho_{ss})=0$, if and only if $[L_j\otimes\id_{S'},\rho_{ss}]=0$ for every $j$. The Hilbert space of the register decomposes as $\mathcal{H}_S\cong\bigoplus_J\mathcal{V}_J\otimes\mathbb{C}^{m_J}$, where $\mathcal{V}_J$ carries the spin-$J$ irreducible representation of $SU(2)$ and $m_J$ is its multiplicity. In this decomposition the stationary states take a simple form.
See Appendix~\ref{sect:stationary_states} for more details.
By Schur's lemma, every operator on $S$ that commutes with the $L_j$ has the form $\bigoplus_J\id_{\mathcal{V}_J}\otimes M_J$. Given our characterization of the stationary state, at long times the GLOB noise depolarizes each factor $\mathcal{V}_J$ and removes the coherences between different values of $J$, but it leaves the multiplicity spaces $\mathbb{C}^{m_J}$ untouched: this is the structure of noiseless subsystems~\cite{KnillLaflammeViola2000,KempeBaconLidarWhaley2001}. Starting from the Bell pairs of Eq.~\eqref{eq:initial_state}, the state of $SS'$ converges to
\begin{equation}\label{eq:rhoinv_def}
\rhoinv=(\mathcal{T}^{(N)}\otimes\mathrm{id}_{S'})(\rho(0)),
\end{equation}
where $\mathcal{T}^{(N)}$ is the orthogonal projection onto the operators that commute with the $L_j$, i.e.\ the average over collective $SU(2)$ rotations~\cite{BartlettRudolphSpekkens2007}. The negativity of these stationary states has a closed form.

\begin{proposition}[Negativity of the invariant state]\label{prop:Ninv}
Let the register $S$ be subject to isotropic global noise, with $H_0=0$, and let $S'$ be noise-free. Then the stationary state reached from $N$ Bell pairs has negativity
\begin{equation}\label{eq:Ninv_closed}
    \Ninv(N) \;=\; \frac{1}{2^{N+1}} \sum_J (2J+1)\, m_J \left( m_J - 1 \right),
\end{equation}
where $m_J$ denotes the multiplicity of the spin-$J$ irreducible representation of $SU(2)$ in $(1/2)^{\otimes N}$, given by the ballot numbers
\begin{equation}\label{eq:multiplicities}
    m_J = \binom{N}{N/2 - J} - \binom{N}{N/2 - J - 1}.
\end{equation}
\end{proposition}

The proof is given in Appendix~\ref{sect:stationary_states}. It immediately follows that:

\begin{corollary}[Threshold at $N=3$]\label{cor:threshold}
$\Ninv(N) > 0$ if and only if at least one irreducible representation occurs with multiplicity $m_J \geq 2$, which happens if and only if $N \geq 3$. For $N \leq 2$, where every $m_J=1$, the stationary state is separable; for every $N \geq 3$ it is entangled.
\end{corollary}

Since the negativity evaluated on the bipartition $S|S'$ cannot increase~\cite{Vidal}, in the GLOB case this quantity decreases monotonically from $\mathcal N(\rho(0))$ to the asymptotic value $\Ninv(N)$. Hence, for $N\geq 3$, $\Ninv>0$ implies $\tauppt=\infty$.
The negativity $\Ninv$ grows as $2^N/(\pi N)$, but the fraction of the initial negativity that survives decreases as $2/(\pi N)$ and is largest for $N=5$. More details on this topic are given in Appendix~\ref{subsec:entanglement_stationary}. Moreover, the effects of different coherent terms $H_0$ on $\rhoinv$ are discussed in Appendix~\ref{sec:ZZ_coupling}.

\section{Numerical Results}\label{sec:numerical_validation}
This section reports the numerical analysis of the entanglement dynamics of the composite register of Fig.~\ref{fig:composite_memory}. We begin by analyzing the PPT time $\tauppt$ of the HOM model as a function of the mixing parameter $\lambda$, which interpolates between the purely global regime (GLOB, $\lambda=0$),
and the purely local one (iLOC, $\lambda=1$), where the entanglement lifetime is finite. More specifically, we study how this curve behaves with respect to the following parameters: the size of the register, the topology of the coherent $ZZ$ coupling, and the distribution of the dephasing rates.

\subsection{Simulation of HOM model}\label{subsec:fragility}

\begin{figure*}[ht!]
    \centering
    \subfloat[][Quasi-homogeneous rates ($\mathrm{std}/\mathrm{mean}<0.20$)]{%
      \includegraphics[width=0.49\textwidth]{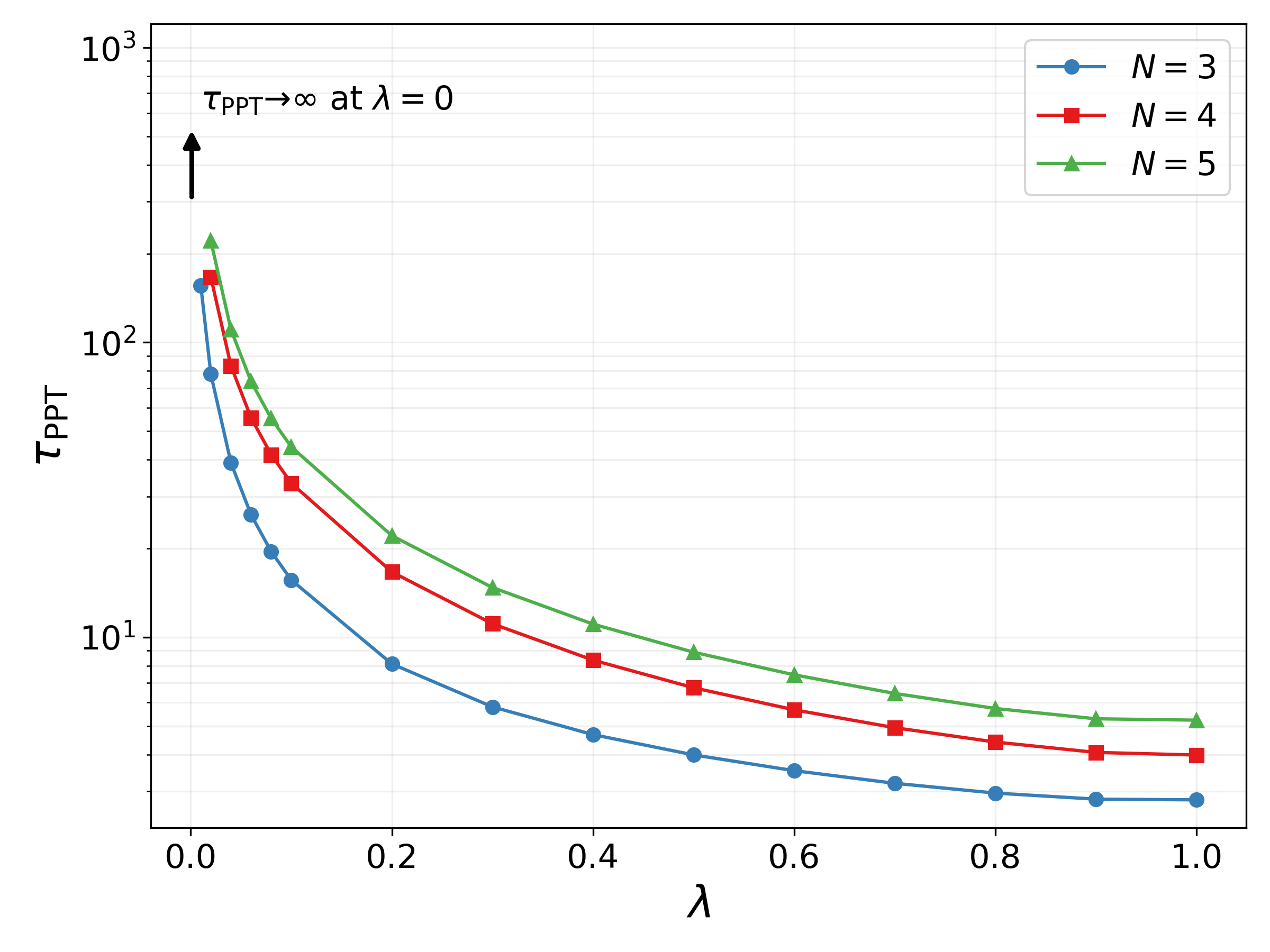}\label{fig:tau_lambda_N_hom}}
    \hfill
    \subfloat[][Disordered rates (no constraint)]{%
      \includegraphics[width=0.49\textwidth]{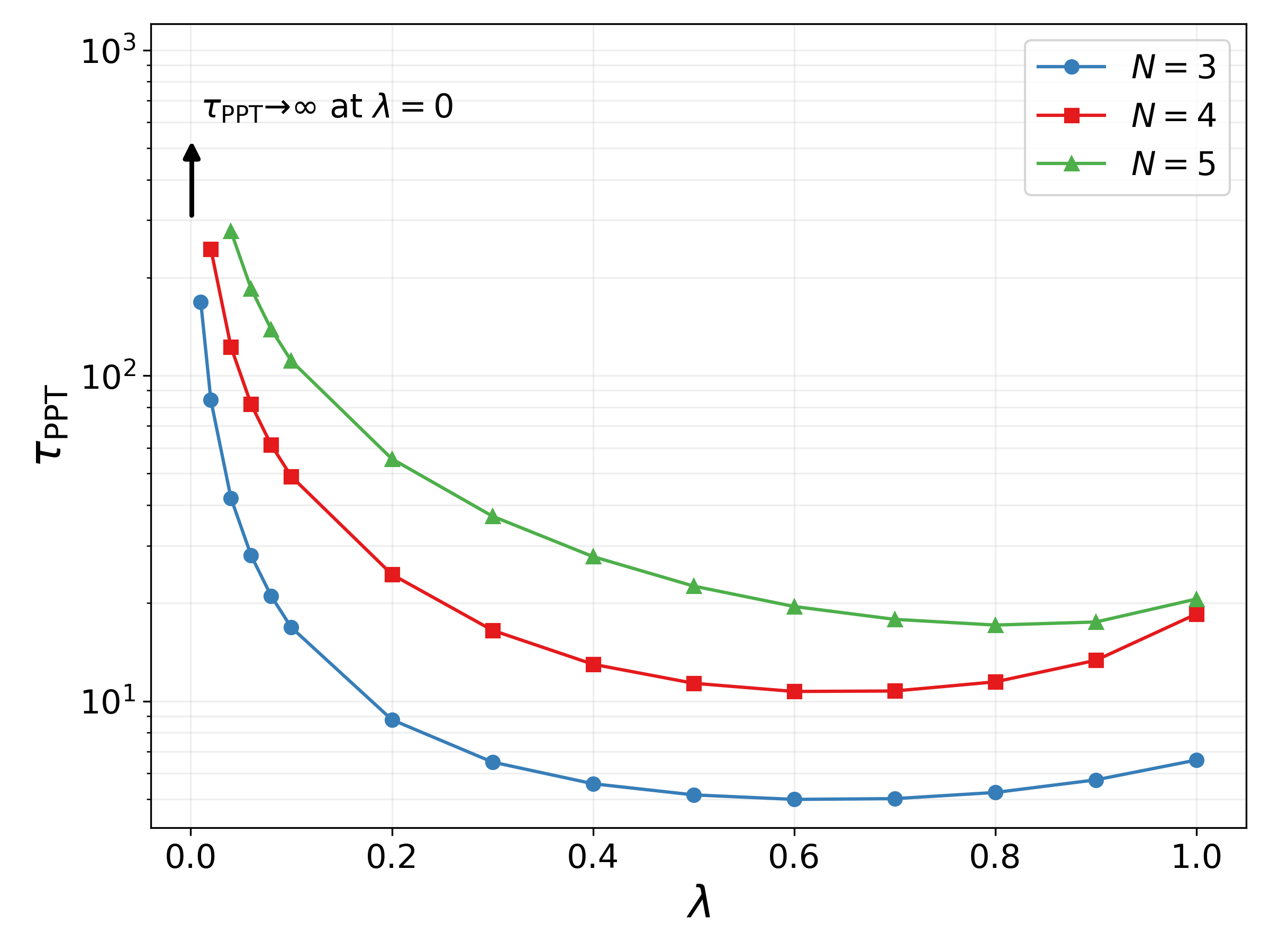}\label{fig:tau_lambda_N_dis}}
    \caption{PPT time as a function of the mixing parameter $\lambda$, in the absence of
    the coherent $ZZ$ term, for $N=3,4,5$ and for the two sampling regimes of the
    dephasing rates. Each curve is a single realization of the sampling, integrated up to $t_{\max}=300$; points with $\tauppt>t_{\max}$, which occur at the smallest values of $\lambda$, are not shown: the arrow marks the divergence of $\tauppt$ at $\lambda=0$. In both regimes the lifetime follows the power law $\tauppt \simeq A_N/\lambda$ up to
    $\lambda\simeq0.1$. The two regimes differ at the opposite end: with
    quasi-homogeneous rates $\tauppt$ decreases monotonically all the way to
    $\lambda=1$, whereas with disordered rates it passes through a minimum and rises
    again.}
    \label{fig:tau_lambda_N}
\end{figure*}

We study the PPT time, Eq.~\eqref{eq:tau_ppt}, of a system evolving under the homogeneous mixture of the iLOC and GLOB models, Eq.~\eqref{eq:MHOM}, as a function of the parameter $\lambda\in[0,1]$ of the convex combination.
The behavior at the two extremes is known: at $\lambda=0$ (GLOB) the collective protection yields an infinite PPT time for $N \geq 3$ (Sec.~\ref{sec:stationary_main}), while at $\lambda=1$ (iLOC) the register reduces to $N$ independent pairs with finite lifetimes. Exploring the intermediate values allows us to quantify the robustness of this symmetry-protected manifold against local contamination.

To model a realistic distribution of the dephasing rates characterizing the iLOC model, we sample the dephasing rates $\gamma_n = 1/T_{2,n}$ from the \textit{ibm\_pittsburgh} processor calibration data (Appendix~\ref{appendix:calibration}), contrasting two different regimes. In the \emph{quasi-homogeneous} sampling regime, we restrict the sampling to qubits having similar dephasing rates, by requiring the ratio between the standard deviation and the mean of the $N$ sampled rates to be smaller than $0.20$.
Instead, in the \emph{disordered} sampling regime, we draw the {$T_{2,n}$} uniformly at random between the smallest and the largest measured value and do not impose any constraint, including the possibility of sampling very different dephasing rates.

In Figure~\ref{fig:tau_lambda_N}, we show how the introduction of iLOC noise leads to a sharp reduction in the PPT time. For small values of $\lambda$, this drop follows the power law
\begin{equation}\label{eq:tau_inverse_lambda}
    \tauppt(\lambda) \;\simeq\; \frac{A_N}{\lambda}, \qquad \lambda \lesssim 0.1 ,
\end{equation}
where $A_N$ is an amplitude that grows with the register size. 
The scaling given by Eq.~\eqref{eq:tau_inverse_lambda} is observed for $N=3,4,5$ and both sampling regimes.

Hence, any nonzero amount of local noise breaks the symmetry protection.

As the local noise becomes dominant, the two sampling regimes exhibit differences. By considering quasi-homogeneous rates, the PPT time decreases monotonically all the way to $\lambda=1$. Here, the final lifetime scales linearly with the register size, namely $\tauppt(1) \simeq N$. This is a direct consequence of the normalization constraint $\Tr[K]=2^N$, which distributes the same total noise power across $N$ qubits, effectively scaling down the single-qubit rate as $1/N$. 

An interesting behavior is observed in the case of disordered sampling of the dephasing rates at large $\lambda$. The decay curve becomes non-monotonic: $\tauppt(\lambda)$ reaches a shallow minimum at $\lambda \simeq 0.6$ (for $N=3,4$) and $\lambda \simeq 0.8$ (for $N=5$), before rising again towards the local endpoint. This shape indicates that, in the presence of strong hardware disorder, a convex mixture of global and local noise can be more destructive to the entanglement than purely independent local noise. This non-monotonic behavior is analyzed in Sec.~\ref{subsubsec:lucky_qubit}.

\subsection{Effect of the $ZZ$ coupling topology}\label{subsec:topology_numerics}

\begin{figure*}[ht!]
    \centering
    \subfloat[][Quasi-homogeneous rates]{%
      \includegraphics[scale=0.5]{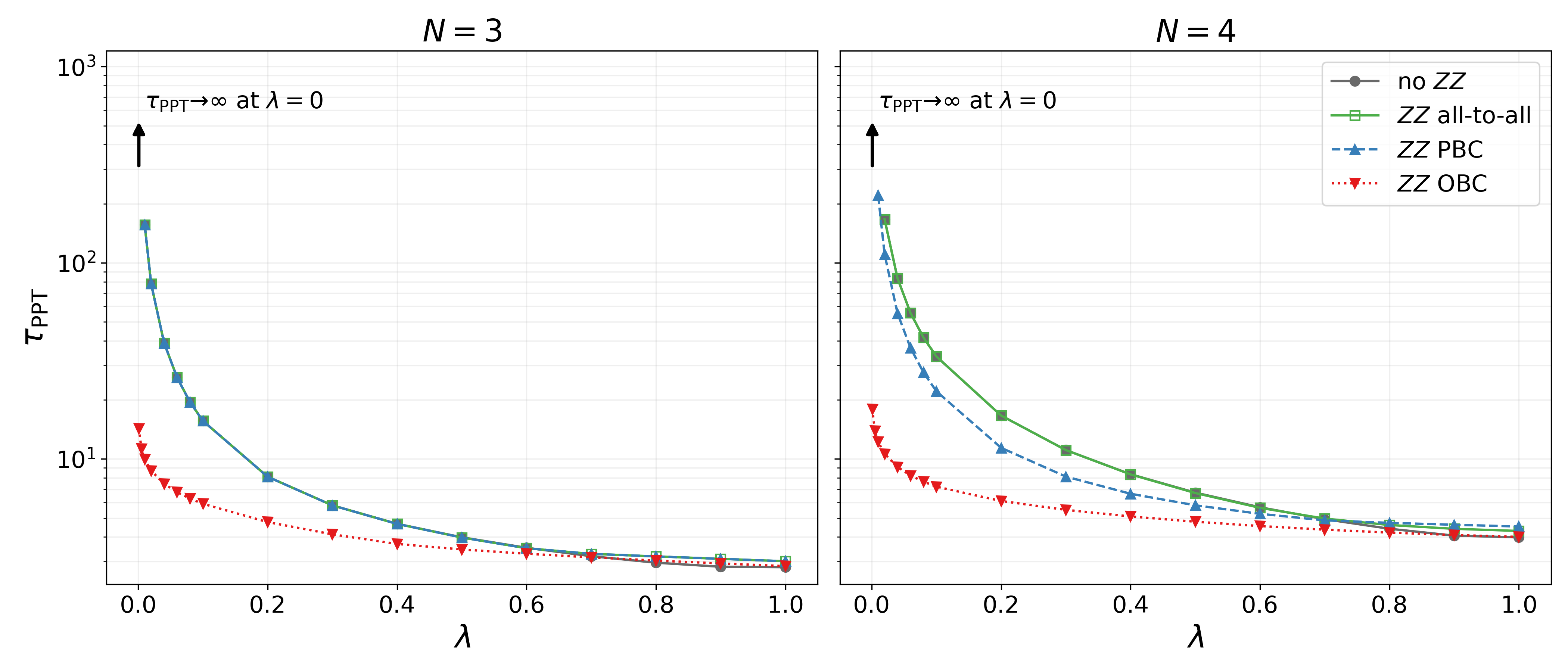}\label{fig:topology_hom}}\\
    \subfloat[][Disordered rates]{%
      \includegraphics[scale=0.5]{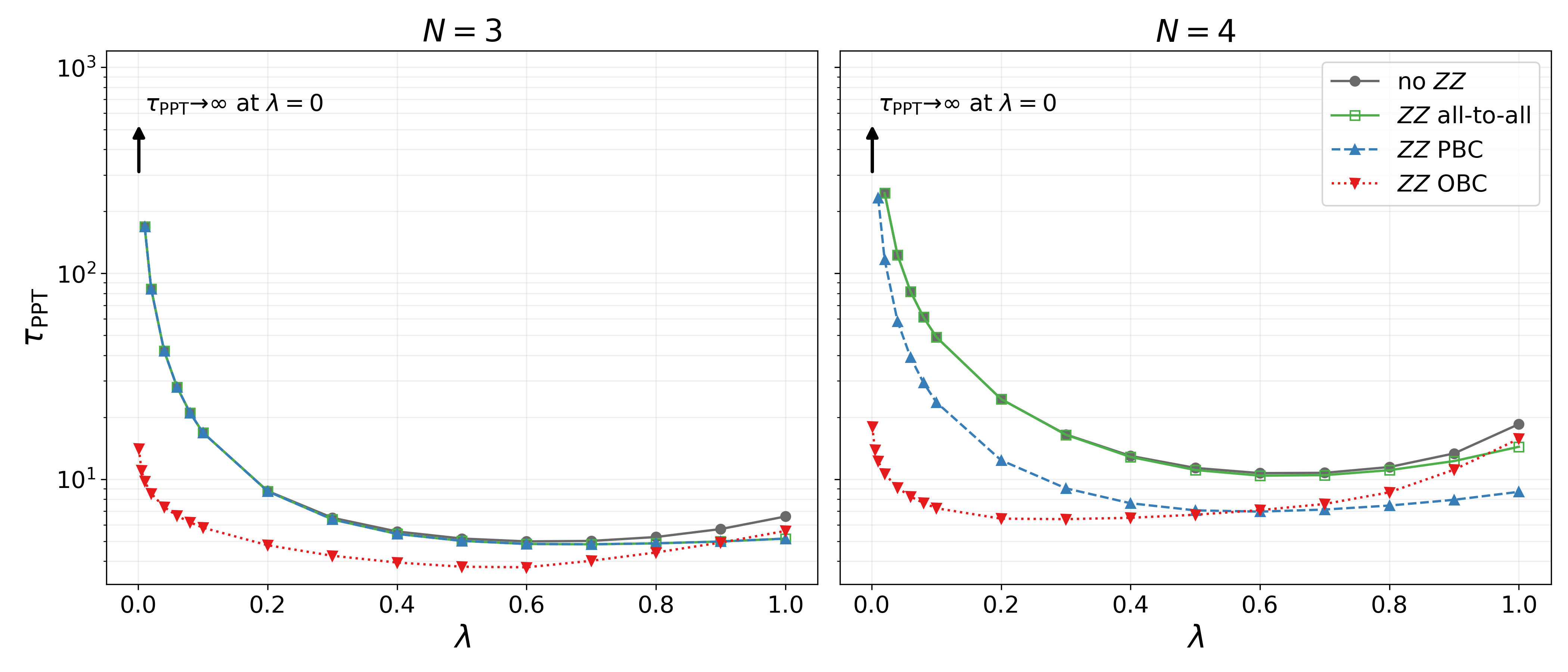}\label{fig:topology_dis}}
    \caption{PPT time as a function of the mixing parameter $\lambda$ for $N=3$ and $N=4$, without the
    coherent term (no $ZZ$) and for the three $ZZ$ topologies ($I=5$), in the two sampling
    regimes. Points with $\tauppt>t_{\max}=300$ are not shown: the arrow marks the divergence at $\lambda=0$ without $ZZ$ term and for the all-to-all and PBC couplings.
    For $N=3$ PBC coincides with all-to-all, and both curves are superimposed on the one without $ZZ$ term at small $\lambda$.
    At small $\lambda$ the OBC curves lie below the others, and their PPT time grows only logarithmically as $\lambda\to0$. The ordering of Eq.~\eqref{eq:topology_ordering_num} holds at small $\lambda$ and is lost as $\lambda\to1$: with disordered rates and $N=4$, at $\lambda=1$, $\tauppt = 15.7$ for OBC, $\tauppt = 14.4$ for all-to-all and $\tauppt = 8.7$ for PBC. At $\lambda=1$ the $ZZ$ coupling lengthens the PPT time by up to $14\%$ with quasi-homogeneous rates and shortens it by $15\%$ to $53\%$ with disordered rates.}
    \label{fig:topology}
\end{figure*}

In this section, we analyze the case of a coherent $ZZ$ coupling in addition to the $\lambda$-weighted combination of local and global noise, as shown in Fig.~\ref{fig:topology}.
These plots show the curves of $\tauppt$ as a function of $\lambda$ for $N=3$ and $N=4$, for the three geometries of the $ZZ$ term: OBC, PBC, and all-to-all.

At $\lambda=0$ the lifetime diverges whenever the coherent term belongs to the collective algebra $\mathcal{A}$ generated by the $\{L_j\}$, namely for the all-to-all coupling (notice that the PBC and the all-to-all couplings coincide for $N=3$). The amplitude $A_N$ of the all-to-all curve is indistinguishable from the one without coherent term: a Hamiltonian in $\mathcal{A}$ commutes with every stationary state of the collective noise. See Appendix~\ref{sec:ZZ_coupling} for more details on the effect and the symmetries of the different Hamiltonian terms.

Membership in $\mathcal{A}$ is, however, sufficient and not necessary for the divergence of the lifetime. For PBC with $N=4$, 
the evolution of the system converges to a state $\rhoinv^{\mathrm{PBC}}$ that is different from
$\rhoinv$, where $\rhoinv$  is the stationary state achieved evolving the system solely with the GLOB noise, without any coherent contribution. Nonetheless, the lifetime still diverges: the data obey the same $1/\lambda$ law, with a reduced amplitude.
This situation is discussed in Appendix~\ref{subsec:PBC}, where direct integration gives an asymptotic negativity of $\mathcal{N}(\rhoinv^{\mathrm{PBC}})=3/16<\Ninv(4)=5/8$. OBC is the only geometry that behaves differently: it destroys the stationary entanglement, and $\tauppt$ no longer follows the $1/\lambda$ law, but grows only logarithmically as $\lambda\to0$.

Away from $\lambda = 0$ the two sampling regimes, namely quasi-homogeneous and disordered,
must be read separately. For small $\lambda$, in both regimes, the topologies are ordered as
\begin{equation}\label{eq:topology_ordering_num}
    \tauppt^{\text{all-to-all}} \;\geq\; \tauppt^{\text{PBC}} \;\geq\; \tauppt^{\text{OBC}}.
\end{equation}
This hierarchy is not universal: with quasi-homogeneous rates it is already violated for $N=4$ at $\lambda \geq 0.8$, where PBC gives slightly longer PPT times than all-to-all, and with disordered rates it breaks down from $\lambda\simeq0.6$ on, to the point that at $\lambda=1$ OBC gives the longest lifetime of the three. This is expected: Eq.~\eqref{eq:topology_ordering_num} orders the geometries by how much of the collective structure they preserve, and at $\lambda=1$ the noise is purely local, hence there is no collective structure left to preserve.

At $\lambda=1$ the effect of the coherent term likewise depends on
the sampling: with quasi-homogeneous rates the $ZZ$ coupling lengthens the PPT time, whereas with disordered rates it shortens it (Fig.~\ref{fig:topology}). We do not read a general principle into this: at $\lambda=1$ the lifetime is governed by the longest-lived pair (Sec.~\ref{subsubsec:lucky_qubit}), and a coherent coupling redistributes correlations among pairs, which helps when they are alike and hurts when one of them is carrying the entanglement on its own.

The practical reading of Fig.~\ref{fig:topology} is that the coupling geometry is most relevant at small $\lambda$, where the protection is effective. OBC, which is the most common layout in a linear architecture, destroys the stationary entanglement and turns the $1/\lambda$ divergence into a logarithmic growth, whereas PBC preserves it, fully for three qubits and with a reduced amplitude for four.

\subsection{The purely local limit and the lucky qubit}\label{subsubsec:lucky_qubit}

In this section, we discuss the non-monotonic behavior observed in Fig.~\ref{fig:tau_lambda_N_dis}.
Its origin lies in the structure of the purely local limit. At $\lambda=1$ the register decomposes into $N$ independent pairs, and the
composite state remains NPT as long as \emph{at least one} pair is still entangled, so
that
\begin{equation}\label{eq:max_rule}
    \tauppt^{(\text{tot})} = \max_{n} \tauppt^{(n)} .
\end{equation}
The lifetime of the register is therefore governed by its \emph{best} qubit. When the rates are drawn from a broad distribution, a single long-lived qubit keeps the whole register entangled. When we consider values of $\lambda$ smaller than 1, we couple the system qubits through the collective component, destroying this ``best-of-$N$'' behavior, while the symmetry protection becomes exact only at $\lambda=0$; this produces a minimum in between.

The comparison between the two panels of Fig.~\ref{fig:tau_lambda_N} isolates the mechanism. The effect is driven by disorder and not by system size: with quasi-homogeneous rates the profile decreases monotonically for $N=3,4$ and $5$ alike, and the upturn appears as soon as the constraint on the coefficient of variation is removed, for the same register sizes. Note that each curve is a single realization of the sampling rather than an average, so the size of the upturn is itself a random variable. Moreover, it is worth noting that, since Eq.~\eqref{eq:max_rule} is a maximum over $N$ samples, its typical value does grow with $N$ and, therefore, the upturn is expected to become more pronounced for larger registers on average.

\section{Metastability under global/local mixing}
\label{sec:collective-metastability}

Numerical simulations indicate that introducing local dissipation renders the PPT time finite; however, in the limit of small $\lambda$, the problem can be tackled analytically via metastability theory. Hence, we ask under which conditions the stationary states of the collective
dissipator remain long lived after local dissipation is introduced, i.e.\ in the
HOM model of Eq.~\eqref{eq:MHOM} with $H_0=0$, for  $\lambda\to0$.
Let $\mathcal{T}^{(N)}$ be the projection onto the collective stationary states of the GLOB model,
i.e.\ onto the operators commuting with the $L_j$ (Sec.~\ref{sec:stationary_main}),
and let $\rho_{ss}^S=\mathcal{T}^{(N)}(\rho_{ss}^S)$ be a generic stationary
state of the GLOB evolution on $S$. Metastability requires that the local perturbation
induces a nonzero drift of this state on a time scale much longer than
GLOB relaxation. This corresponds to a separation between the
eigenvalues descending from the collective zero eigenspace and the
remaining spectrum ~\cite{Macieszczak2016}.

For $\lambda \ll 1$, the local dissipator $\lambda\mathcal{L}_{\text{iLOC}}$ acts as a weak perturbation on $\mathcal{L}_{\text{GLOB}}$, lifting the degeneracy of its zero eigenvalues. To first order in perturbation theory, the slow dynamics induced within the collective stationary manifold is captured by projecting the local generator onto the range of $\mathcal{T}^{(N)}$. We therefore introduce the projected generator
\begin{equation}
 \mathcal K
 =\mathcal{T}^{(N)}\mathcal{L}_{\text{iLOC}}\mathcal{T}^{(N)},
 \label{eq:ms-projected-generator}
\end{equation}
restricted to the range of $\mathcal{T}^{(N)}$, which governs the leading splitting of the collective zero modes. A negative eigenvalue $\kappa_a$ of $\mathcal K$ produces an eigenvalue $\mu_a=\lambda\kappa_a+O(\lambda^2)$ of the full generator, and hence a lifetime proportional to $\lambda^{-1}$, provided that the resulting rate is well separated from collective relaxation.
For isotropic local rates, $c_{xn}=c_{yn}=c_{zn}$, this
description is exact: the GLOB and iLOC dissipators commute, and
$\mathcal{L}_{\text{iLOC}}$ preserves the range of $\mathcal{T}^{(N)}$.
Consequently,
\begin{equation}
 \rho(t)=e^{\lambda t\mathcal K}\rho_{ss}^S
 \qquad
 \text{if } \quad \rho(0)=\rho_{ss}^S.
 \label{eq:ms-exact-restriction}
\end{equation}
Local dissipation therefore moves states within the collective stationary
manifold while erasing the information distinguishing its different
stationary states. Its only stationary state is the maximally mixed one,
$\id/2^N$ on $S$; every other collective stationary state relaxes in a finite
time for $\lambda>0$.
Indeed, we note that the iLOC model describes non-zero dephasing noise acting along each axis of the qubit (see Eq.~\eqref{eq:MLOC}).

To quantify the time scale of this local drift, we examine the spectrum of $\lambda\mathcal K$. For identical local rates, $c_{jn}=c$, the GLOB stationary modes decompose according to the number of qubits $w$ on which they act non-trivially ($w=2,\dots,N$), with each mode decaying exponentially at a rate $8c\lambda w$ (Appendix~\ref{app:metastability}). Consequently, for $N\geq2$, the longest-lived correlations within the protected manifold are the two-qubit modes, which set the slowest nonzero decay rate $g_{\mathrm s}$ and the corresponding asymptotic relaxation time $\tau_{\mathrm s} = g_{\mathrm s}^{-1}$:
\begin{equation}
 g_{\mathrm s}=16c\lambda,
 \qquad
 \tau_{\mathrm s}=\frac{1}{16c\lambda}=\frac{3N}{8\lambda},
 \label{eq:ms-slow-time}
\end{equation}
where the last expression uses the normalization of Appendix~\ref{appendix:calibration}, $c=1/(6N)$. This rate $g_{\mathrm s}$ governs the late-time relaxation tail whenever the initial state has a nonzero projection onto the corresponding slow eigenspace. A particular observable must also overlap that eigenspace to detect this rate; other preparations or observables can give a different prefactor, while retaining the inverse-$\lambda$ scaling (Appendix~\ref{app:metastability}).

More generally, Eq.~\eqref{eq:ms-exact-restriction} shows that the time $t$ and the mixing parameter $\lambda$ enter the evolution solely through the rescaled dimensionless time $s = \lambda t$. Changing $\lambda$ therefore simply rescales the speed of the trajectory without altering its path. 
Consequently, 
considering an initial state that belongs to the invariant subspace of the GLOB noise, the time $T_\delta(\lambda)$ required to reach any prescribed relaxation threshold $\delta$, such as a fixed drop in an observable, a given distance from the initial state, or the vanishing of entanglement negativity at $\tauppt$, occurs at a fixed value $s_\delta$ of the rescaled time, and thus obeys
\begin{equation}
 T_{\delta}(\lambda)=\frac{s_{\delta}}{\lambda},
 \label{eq:ms-threshold-scaling}
\end{equation}
with $s_\delta$ independent of $\lambda$. This time-rescaling property directly explains the $1/\lambda$ law observed for $\tauppt$: the inverse-$\lambda$ scaling is a structural consequence of how local noise lifts the GLOB zero modes.

For this slow evolution to qualify as a metastable regime, its time scale must be well separated from the initial fast GLOB transient. Specifically, the GLOB noise must drive the system into its corresponding stationary manifold much faster than the local noise degrades the correlations within it. For identical rates, the slowest GLOB relaxation rate outside the stationary manifold is $g_\perp=8c$ (independently of $\lambda$), whereas the fastest local decay rate within the manifold is $8cN\lambda$, corresponding to $N$-qubit correlations (Appendix~\ref{app:metastability}). Preserving the entire GLOB stationary profile at fixed $N$ therefore requires
\begin{equation}
 8cN\lambda\ll g_\perp,
 \label{eq:ms-window}
\end{equation}
which simplifies to the condition $\lambda N\ll1$. If the system is initialized directly in a GLOB stationary state, the fast preparation transient is absent and the upper bound in Eq.~\eqref{eq:ms-window} alone guarantees a quasi-stationary plateau. For a generic initial state $\rho(0)$ (such as the $N$ Bell pairs), this time window ensures that the system first relaxes under GLOB noise towards $\mathcal{T}^{(N)}(\rho(0))$ before experiencing any appreciable local drift. State-dependent, less restrictive conditions and explicit error bounds are derived in Appendix~\ref{app:metastability}. Note that requiring only $g_{\mathrm s}\ll g_\perp$ isolates the slowest two-qubit modes, and is not sufficient to guarantee that all multi-qubit components of a generic GLOB stationary state survive the initial transient when $N$ is large.

\section{Conclusions and Outlook}\label{sec:conclusions}

We have studied how the spatial correlation structure of Markovian noise determines the degradation of the entanglement stored in a quantum register formed by $N$ Bell pairs, comparing independent local noise with collective global noise of the same total strength, the latter being fixed by equating the traces of the corresponding Kossakowski matrices.

Global noise does not destroy entanglement, as measured by the negativity, completely. Its stationary states form the commutant of the algebra generated by the total spin operators, which is the structure known from the theory of decoherence-free subspaces and noiseless subsystems \cite{ZanardiRasetti1997,KnillLaflammeViola2000,LidarWhaley2003}, and the state reached from $N$ Bell pairs retains a negativity that we computed in closed form in Eq.~\eqref{eq:Ninv_closed}, as a function of the multiplicities $m_J$ of the irreducible representations of $SU(2)$. The formula shows the mechanism: entanglement survives in the multiplicity spaces, on which the collective generators $\{L_{j}\}_{j\in \{x,y,z\}}$ act trivially, and it therefore vanishes exactly when every representation occurs once. Since this happens only for $N \leq 2$, the stationary state is separable for $N=2$ and entangled for every $N \geq 3$. Because the dissipative dynamics is a local channel on the bipartition, the negativity is non-increasing, and a strictly positive stationary value implies that the register never becomes PPT: the PPT time is genuinely infinite, and not merely larger than the numerical integration window.

This protection, however, should not be mistaken for a practical guarantee as two distinct mechanisms can destroy it. First, contaminating the global noise with an independent local component of weight $\lambda$ restores finite lifetimes for every $\lambda>0$: the collective stationary states become metastable (Sec.~\ref{sec:collective-metastability}), and the simulations show that the lifetime scales as $\tauppt\simeq A_N/\lambda$.

Second, a coherent $ZZ$ term degrades the protection unless its topology is compatible with the collective algebra. The all-to-all coupling, being a function of $L_z$, leaves the invariant manifold untouched. PBC coincides with it for $N=3$ and, for $N=4$, reduces the value of the asymptotic negativity, without destroying it, whereas OBC destroys the protection already at $N=3$. Moreover, even in the exactly protected case, the surviving fraction of entanglement decreases as $\Ninv/\mathcal{N}(\rho(0)) \simeq 2/(\pi N)$, so that the protected sector becomes relatively less important as the register grows.

A natural continuation concerns \emph{encoded} registers. Throughout this work the register is initialized in unencoded Bell pairs, which is the relevant configuration for a register used to store distributed entanglement, but it is not the configuration that best exploits the protected structure. Since the collective noise acts trivially on the multiplicity factors $\mathbb{C}^{m_J}$, an encoding that places the logical information there is immune to it by construction~\cite{ZanardiRasetti1997,KnillLaflammeViola2000}. 
\begin{acknowledgments}
We thank Francesco Caravelli for useful discussions.
We acknowledge financial support by MUR (Ministero dell’Università e della Ricerca) through the PNRR MUR project PE0000023-NQSTI.
Parts of this manuscript were drafted and edited with the assistance of an AI language model (mostly Opus 5 and Opus 5.5 of Claude, Anthropic). All the results are original and obtained and verified by the authors, who take full responsibility for the content of the paper.
\end{acknowledgments}

\bibliography{bibliography}

\appendix
\clearpage 
\widetext

\section{The noise model}\label{app:master_equation}

In this appendix we derive the master equation~\eqref{eq:master}, write the noise models in Lindblad form to compare their strength, and describe how the rates are calibrated.

\subsection{Derivation of the master equation}\label{app:derivation}

The noise affecting the control lines of the register $S$ is modeled through a stochastic Hamiltonian. Each qubit $n\in\{1,\dots,N\}$ of $S$ interacts with the environment via three independent control lines, one for each axis $j\in\{x,y,z\}$; fluctuations along different axes are independent, while those of different qubits along the same axis can be correlated. The time-dependent Hamiltonian is:
\begin{equation}\label{eq:hamstoc}
H(t) = H_0 + \sum_{n=1}^N \sum_{j\in \{x,y,z\}} \xi_{n,j}(t)\, \sigma_{n,j},
\end{equation}
where $H_0$ is the noise-free Hamiltonian (Sec.~\ref{sec:model} and Appendix~\ref{sec:ZZ_coupling}) and the $\xi_{n,j}(t)$ are stochastic variables representing the fluctuations in the $j$-th control line of the $n$-th
qubit. We assume these stochastic variables follow a Gaussian process with zero mean. In the limit of a memoryless
environment (white noise approximation), all the relevant statistical information is encoded in the correlation matrix:
\begin{equation}\label{eq:hypcorr}
\langle \xi_{n,j}(t)\, \xi_{n',j'}(s) \rangle = 2D_{jnn'}\, \delta_{jj'}\, \delta(t-s),
\end{equation}
where $2D_{jnn'}$ is the covariance of the fluctuations along the $j$-axis between qubits $n$ and $n'$, and the factor $2$ is chosen so that $D_{jnn'}$ enters the master equation without numerical prefactors.

In the interaction picture with respect to $H_0$, $\tilde{\rho}_\xi(t) = e^{iH_0t}\rho_\xi(t)e^{-iH_0t}$, the von Neumann equation reads
\begin{equation}\label{eq:vN_stoch}
\frac{d}{dt}\tilde{\rho}_\xi(t) = -i\sum_{n,j}\xi_{n,j}(t)\Big[\tilde{\sigma}_{n,j}(t),\tilde{\rho}_\xi(t)\Big],
\end{equation}
with $\tilde{\sigma}_{n,j}(t) = e^{iH_0t}\sigma_{n,j}e^{-iH_0t}$. Following the standard derivation of the Redfield equation~\cite{Petruccione}, we integrate Eq.~\eqref{eq:vN_stoch} formally, substitute the result back into its right-hand side, and average over the noise. The first-order term vanishes, because $\langle\xi_{n,j}(t)\rangle = 0$ and the initial state is deterministic, and the average state $\tilde{\rho}(t) = \langle\tilde{\rho}_\xi(t)\rangle$ obeys
\begin{equation}\label{eq:redfield_like}
\begin{split}
\frac{d}{dt}\tilde{\rho}(t) = -\sum_{n,n'}\sum_{j,j'}\int_0^t ds\, &\langle \xi_{n,j}(t)\,\xi_{n',j'}(s)\rangle \\
&\times\Big[\tilde{\sigma}_{n,j}(t),\Big[\tilde{\sigma}_{n',j'}(s),\tilde{\rho}(s)\Big]\Big].
\end{split}
\end{equation}
This step uses the factorization $\langle \xi_{n,j}(t)\,\xi_{n',j'}(s)\,\tilde{\rho}_\xi(s)\rangle \simeq \langle\xi_{n,j}(t)\,\xi_{n',j'}(s)\rangle\,\tilde{\rho}(s)$, the classical counterpart of the Born approximation, which is justified when the correlation time of the fluctuations is short compared with the time scale over which they modify the state, as in Eq.~\eqref{eq:hypcorr}. Inserting Eq.~\eqref{eq:hypcorr}, we obtain:
\begin{equation}\label{eq:master_interaction}
\frac{d}{dt}\tilde{\rho}(t) = -\sum_{j}\sum_{n,n'} D_{jnn'}\Big[\tilde{\sigma}_{n,j}(t),\Big[\tilde{\sigma}_{n',j}(t),\tilde{\rho}(t)\Big]\Big].
\end{equation}
Finally, in the Schr\"odinger picture, $\rho(t) = e^{-iH_0t}\tilde{\rho}(t)e^{iH_0t}$, differentiating the conjugation produces the coherent term $-i[H_0,\rho(t)]$, while in the dissipator the conjugation undoes the rotation of the operators, $\tilde{\sigma}_{n,j}(t)\to\sigma_{n,j}$. This gives Eq.~\eqref{eq:master}.

\subsection{Kossakowski matrices and noise strength}\label{sec:comparing}

To compare the noise models at equal strength, we write them in Lindblad form on the orthonormal basis of normalized Pauli strings,
\begin{equation}\label{eq:pauli_basis}
F_{\boldsymbol{\alpha}} = \frac{\sigma_{\alpha_1}\otimes\cdots\otimes\sigma_{\alpha_N}}{\sqrt{2^N}}, \qquad \alpha_k\in\{0,x,y,z\},
\end{equation}
with $\sigma_0=\id$ and $\Tr[F_{\boldsymbol{\alpha}}F_{\boldsymbol{\beta}}]=\delta_{\boldsymbol{\alpha}\boldsymbol{\beta}}$. The dissipators involve only the normalized single-qubit operators $F_{n,j}=\sigma_{n,j}/\sqrt{2^N}$.
We recall that for each axis $j$, the spatial correlations are specified by a real, symmetric, positive semidefinite $N\times N$ matrix $\mathbf{D}_j$, with entries $D_{jnn'}$.
Hence, the double commutators of Eq.~\eqref{eq:master} can be rewritten as
\begin{equation}\label{eq:lindblad_K}
-\sum_{n,n'} D_{jnn'}\Big[\sigma_{n,j},\Big[\sigma_{n',j},\rho\Big]\Big]
=\sum_{n,n'} 2^{N+1}D_{jnn'}\Big(F_{n,j}\,\rho\,F_{n',j}-\tfrac{1}{2}\big\{F_{n',j}F_{n,j},\rho\big\}\Big),
\end{equation}
so that the Kossakowski matrix of the dissipator, in the basis $\{F_{n,j}\}$, is
\begin{equation}\label{eq:K_general}
K_{(n,j),(n',j')} = 2^{N+1}\, D_{jnn'}\,\delta_{jj'} ,
\end{equation}
that is, $K=2^{N+1}\bigoplus_j\mathbf{D}_j$ once the basis is ordered by axis. Its trace, $\Tr[K]=2^{N+1}\sum_j\Tr[\mathbf{D}_j]$, measures the total strength of the noise.

For iLOC noise, $D_{jnn'}=\delta_{nn'}c_{jn}$, and $K_{\text{iLOC}}$ is diagonal, with the $3N$ nonzero eigenvalues $2^{N+1}c_{jn}$: the noise is spread over $3N$ independent channels. For GLOB noise, $D_{jnn'}=c_j$ for all $n,n'$, so that each block $2^{N+1}c_j\,\mathbf{u}\mathbf{u}^{\mathsf T}$, with $\mathbf{u}=(1,\dots,1)^{\mathsf T}$, has rank one, with eigenvalue $2^{N+1}Nc_j$ and eigenoperator $L_j/\sqrt{2^NN}$: the noise acts through a single collective channel per axis. The traces are those of Eq.~\eqref{eq:traces}, and the choice of Eq.~\eqref{eq:equal_strength} makes them equal. Since $K_{\text{HOM}}=\lambda K_{\text{iLOC}}+(1-\lambda)K_{\text{GLOB}}$, the HOM model has the same trace for every $\lambda$: the three models differ only in how the noise is distributed, not in its total amount.

\subsection{Calibration of the rates}\label{appendix:calibration}

To anchor our numerical simulations to realistic physical parameters, local dissipation rates are extracted from experimental $T_{2}$ coherence times of the 156-qubit \textit{ibm\_pittsburgh} processor (calibration of 2025-10-31, $T_{2} \in [10.995, 679.378]\,\mu\text{s}$). For each site $n$, the local dephasing rate is defined as $\gamma_n = 1/T_{2,n}$. In each simulation run, parameters $\{T_{2,n}\}_{n=1}^{N}$ are sampled directly from this calibration dataset in the quasi-homogeneous regime, and uniformly at random within the interval above in the disordered regime.

Assuming isotropic noise along the three spatial directions, we define the directional unit vector $\mathbf{\hat{c}} = \frac{1}{\sqrt{3}}(1,1,1)$. The local noise vector for site $n$ is thus set to $\mathbf{c}^{(n)}_{\text{iLOC}} = \gamma_{n}\mathbf{\hat{c}}$. The collective noise model is constructed using the sample-averaged vector:
\begin{equation}
    \mathbf{c}_{\text{GLOB}} = \frac{1}{N} \sum_{n=1}^N \mathbf{c}^{(n)}_{\text{iLOC}}.
\end{equation}

To enable a consistent comparison between local and collective noise models, we enforce a trace-normalization condition $\Tr[K] = 2^N$ on the respective Kossakowski matrices. This removes the overall scale of the sampled $T_2$ values, so that only their relative disorder enters the dynamics. The resulting rates are
\begin{equation}\label{eq:calibrated_rates}
c_{jn}=\frac{\gamma_n}{6\sum_{m}\gamma_m},\qquad c_j=\frac{1}{6N}.
\end{equation}
All the times quoted in Sec.~\ref{sec:numerical_validation} refer to these units, as does the $ZZ$ coupling $I=5$.

\section{Stationary states of the global noise}\label{sect:stationary_states}

In this appendix we derive the stationary states of the GLOB dynamics and prove Proposition~\ref{prop:Ninv}. We set $H_0=0$ and $c_j=c$ for all $j$; the coherent term is treated in Appendix~\ref{sec:ZZ_coupling}.

\subsection{Stationarity condition and Schur decomposition}\label{subsec:schur}

Before starting with the GLOB noise, we recall that in the local (iLOC) case, where each qubit $s_n \in S$ interacts with an independent environment and $H_0$ does not contain two-site terms, the decoherence process acts on each pair $(s_n, s'_n)$ individually, and the register behaves as a collection of $N$ independent quantum channels. The register remains NPT as long as at least one pair is NPT, so that its PPT time is the largest PPT time of the pairs, Eq.~\eqref{eq:max_rule}, and no entanglement survives at long times.

Conversely, the GLOB regime introduces collective interactions through the global generators $L_j = \sum_{n=1}^N \sigma_{n,j}$ (with $j \in \{x,y,z\}$) that correspond to the total spin generators of the register $S$. These collective couplings can mediate correlations between the qubits and, although they act on every qubit of $S$, they give rise to symmetry-protected subspaces that remain immune to their own dissipative action.

The master equation in the GLOB case, assuming $c_j = c$ for all $j$ (isotropic noise), is characterized by the following stationary condition:
\begin{equation}
\sum_{j\in \{x,y,z\}} \, [L_j \otimes \id_{S'}, [L_j \otimes \id_{S'}, \rho_{ss}]] = 0.
\end{equation}
Since the generators $L_j$ are Hermitian, this second-order commutation relation is satisfied if and only if this global stationary state commutes with each collective generator individually:
\begin{equation}\label{eq:commutation_cond}
[L_j \otimes \id_{S'}, \rho_{ss}] = 0, \quad \forall \ j.
\end{equation}
This condition implies that the stationary state must be invariant under the collective adjoint action of the $SU(2)$ group on the register $S$. To solve Eq.~\eqref{eq:commutation_cond}, we decompose the global density matrix on an orthonormal basis $\{\ket{k}_{S'}\}$ of the $2^N$-dimensional Hilbert space of the noise-free register $S'$:
\begin{equation}
\rho_{ss} = \sum_{k,l=1}^{2^N} \rho_S^{(kl)} \otimes |k \rangle_{S'} \langle l|, \label{eq:statedec_global}
\end{equation}
where the operators $\rho_S^{(kl)}$ act on $\mathcal{H}_S$ and satisfy $\rho_S^{(kl)} = (\rho_S^{(lk)})^{\dagger}$, since $\rho_{ss}$ is self-adjoint. The commutation requirement in Eq.~\eqref{eq:commutation_cond} translates into a set of constraints for each operator $\rho_S^{(kl)}$:
\begin{equation}\label{steady_global}
[L_j, \rho_S^{(kl)}] = 0, \quad \forall \ j, k, l.
\end{equation}
In other words, every block $\rho_S^{(kl)}$ of the global stationary state must be an operator that commutes with the total spin of the $N$-qubit system $S$.

\subsubsection{Application of Schur's Lemma}\label{subsec:schur_subsub}
The requirement that $\rho_S^{(kl)}$ commutes with all generators $L_j$ places fundamental constraints on its structure, which can be imposed using Schur's Lemma \cite{Applebaum2014}. According to the representation theory of $SU(2)$, the Hilbert space $\mathcal{H}_S$ decomposes into a direct sum of irreducible representations (irreps) $\mathcal{V}_J$, each appearing with multiplicity $m_J$
\begin{equation}
\mathcal{H}_S \cong \bigoplus_J \left(\mathcal{V}_J \otimes \mathbb{C}^{m_J}\right),
\end{equation}
where $J$ denotes the total angular momentum quantum number \cite{Applebaum2014, Klink1983}. We denote by $\ket{J,m,\alpha}$, with $m=-J,\dots,J$ and $\alpha=1,\dots,m_J$, a basis of the $\alpha$-th copy of $\mathcal{V}_J$, with the phases of the different copies chosen consistently (as for the Clebsch--Gordan basis). An example of the explicit form of this basis for $N =3$ is worked out in Appendix~\ref{appendix:explicit_basis}.

In this framework, Schur's Lemma implies three key properties for the operators $\rho_S^{(kl)}$ satisfying Eq.~\eqref{steady_global}:

\begin{enumerate}
\item Within each copy of $\mathcal{V}_J$, $\rho_S^{(kl)}$ acts as a multiple of the identity: no invariant operator can distinguish the magnetic sublevels of a given $J$.
\item Subspaces carrying \emph{inequivalent} irreps cannot be connected: all matrix elements of $\rho_S^{(kl)}$ between different values of $J$ vanish,
\begin{equation}
\bra{J,m,\alpha}\,\rho_S^{(kl)}\,\ket{J',m',\beta} = 0 \qquad \text{for } J\neq J',
\end{equation}
for all $m, m', \alpha, \beta$.
\item Subspaces carrying \emph{equivalent} irreps (i.e.\ two of the $m_J$ copies of the same $J$) can instead be connected, but only through a multiple of the intertwiner between them, which is unique up to a scalar. With the phase convention above, the operators mapping the copy $\beta$ onto the copy $\alpha$ are the multiples of
\begin{equation}\label{eq:intertwiner}
    O^{(J)}_{\alpha\beta} = \sum_{m=-J}^{J} \ket{J,m,\alpha} \bra{J,m,\beta} .
\end{equation}
\end{enumerate}
Consequently, each $\rho_S^{(kl)}$ must take a block-diagonal form:
\begin{equation}\label{eq:commutant_structure}
\rho_S^{(kl)} = \bigoplus_J \left(\id_{\mathcal{V}_J} \otimes M_J^{(kl)}\right),
\end{equation}
where $M_J^{(kl)}$ is an arbitrary $m_J \times m_J$ matrix acting on the multiplicity space; equivalently, the commutant is spanned by the intertwiners of Eq.~\eqref{eq:intertwiner} and has dimension $\sum_J m_J^2$. This decomposition significantly reduces the complexity of finding the stationary states, as it restricts the valid $\rho_{ss}$ to a specific symmetry-protected subspace.

Eq.~\eqref{eq:commutant_structure} is the structure underlying the theory of decoherence-free subspaces and, more generally, of \emph{noiseless subsystems} \cite{ZanardiRasetti1997,LidarChuangWhaley1998,KnillLaflammeViola2000,KempeBaconLidarWhaley2001,LidarWhaley2003}. The collective generators act irreducibly on the factors $\mathcal{V}_J$ and trivially on the multiplicity factors $\mathbb{C}^{m_J}$. Information deliberately encoded in the latter is therefore immune to collective noise. Decoherence-free encodings have been demonstrated, e.g., with trapped ions~\cite{Kielpinski2001}. For $N=3$ one has $m_{1/2} = 2$, which supports exactly one protected logical qubit (the well-known three-qubit noiseless subsystem, realized experimentally in nuclear magnetic resonance~\cite{Viola2001Science}), while for $N=4$ the two copies of the singlet provide the equally well-known four-qubit decoherence-free subspace (for $N=4$ one has $m_{J=0}=2$, $m_{J=1}=3$ and $m_{J=2}=1$). Note that the largest multiplicity for $N=4$ is $m_{J=1}=3$, which supports a protected qutrit: that one is a noiseless \emph{subsystem} and not a subspace, since the three-dimensional factor $\mathcal{V}_{J=1}$ is scrambled by the noise. Only for $J=0$, where $\dim\mathcal{V}_{J=0}=1$, the protected factor coincide with an actual subspace.

What we address here is a different question. Rather than asking how to \emph{encode} information so as to make it immune to the noise, we ask how much entanglement survives in a register that is \emph{not} encoded at all, but simply initialized in $N$ Bell pairs, as would be the case for a register used to store distributed entanglement. The answer, Proposition~\ref{prop:Ninv}, follows from Eq.~\eqref{eq:commutant_structure} and depends only on the multiplicities $m_J$.
An example of the explicit form of the commutant for $N=3$, the resulting block structure of $\rho_S^{(kl)}$, and the projection onto the invariant manifold are worked out in Appendix~\ref{appendix:explicit_basis}.

\subsection{Entanglement of the stationary states}\label{subsec:entanglement_stationary}

For $H_0=0$, the generator $\mathcal{L}_{\text{GLOB}}$ is a sum of double commutators $-[L_j,[L_j,\,\cdot\,]]$ with positive coefficients. Since the $L_j$ are Hermitian, it is self-adjoint with respect to the Hilbert--Schmidt product and has nonpositive eigenvalues. Its kernel contains exactly the operators that commute with all the $L_j\otimes\id_{S'}$: taking the Hilbert--Schmidt product of $\mathcal{L}_{\text{GLOB}}(X)=0$ with $X$ gives $\sum_j\|[L_j\otimes\id_{S'},X]\|_2^2=0$. During the evolution, the components of the state along the eigenvectors with negative eigenvalues decay exponentially, while the component in the kernel does not change. Hence, for $t\to\infty$, $e^{t\mathcal{L}_{\text{GLOB}}}$ converges to the orthogonal projection onto the kernel, $\mathcal{T}^{(N)}\otimes\mathrm{id}_{S'}$. The map $\mathcal{T}^{(N)}$ is the average over collective $SU(2)$ rotations~\cite{BartlettRudolphSpekkens2007},
\begin{equation}\label{eq:ms-twirl}
\mathcal{T}^{(N)}(X)=\int_{SU(2)}dU\,U^{\otimes N}X\,(U^\dagger)^{\otimes N}.
\end{equation}
In the basis of Appendix~\ref{subsec:schur}, it removes the matrix elements between different values of $J$, averages over the magnetic sublevels of each irreducible representation, and leaves the copies untouched:
\begin{equation}\label{eq:ms-schur-projection}
\mathcal{T}^{(N)}(X)=\bigoplus_J\frac{\id_{\mathcal V_J}}{2J+1}\otimes\Tr_{\mathcal V_J}(P_JXP_J),
\end{equation}
where $P_J$ projects onto the complete spin-$J$ sector, including its multiplicity space. Starting from the Bell pairs of Eq.~\eqref{eq:initial_state}, the state of $SS'$ therefore converges to $\rhoinv$, Eq.~\eqref{eq:rhoinv_def}.

\begin{proof}[Proof of Proposition~\ref{prop:Ninv}]
Work in the basis adapted to the decomposition $\mathcal{H}_S \cong \bigoplus_J (\mathcal{V}_J \otimes \mathbb{C}^{m_J})$, writing $\ket{J,m,\alpha}$ with $m=-J,\dots,J$ labelling the $d_J=2J+1$ magnetic sublevels and $\alpha = 1,\dots,m_J$ labelling the copies. On basis operators, the map $\mathcal{T}^{(N)}$ acts as
\begin{equation}
    \mathcal{T}^{(N)}\!\left( \ketbra{J,m,\alpha}{J',m',\alpha'} \right) = \frac{\delta_{JJ'} \delta_{mm'}}{d_J} \sum_{\mu=-J}^{J} \ketbra{J,\mu,\alpha}{J,\mu,\alpha'} .
\end{equation}
Applying this to $\rho(0) = \frac{1}{d}\sum_{i,j} \ketbra{i}{j}_S \otimes \ketbra{i}{j}_{S'}$ with $d = 2^N$, written in the same real basis on $S$ and $S'$, gives
\begin{equation}\label{eq:rhoinv_blocks}
    \rhoinv = \sum_J \frac{1}{d\, d_J} \sum_{\mu,m=-J}^{J} \ketbra{\Psi^J_{\mu m}}{\Psi^J_{\mu m}},
\end{equation}
where $\ket{\Psi^J_{\mu m}} = \sum_{\alpha=1}^{m_J} \ket{J,\mu,\alpha}_S \otimes \ket{J,m,\alpha}_{S'}$ is an unnormalized maximally entangled vector of Schmidt rank $m_J$.

Taking the partial transpose with respect to $S$, each term of Eq.~\eqref{eq:rhoinv_blocks} becomes
\begin{equation}
    \ketbra{\Psi^J_{\mu m}}{\Psi^J_{\mu m}} ^{\Gamma_S} \!=\! \sum_{\alpha,\alpha'} \ketbra{J,\mu,\alpha'}{J,\mu,\alpha} \otimes \ketbra{J,m,\alpha}{J,m,\alpha'},
\end{equation}
which is precisely the swap operator on $\mathbb{C}^{m_J} \otimes \mathbb{C}^{m_J}$. Its spectrum is $\{+1, -1\}$ with multiplicities $m_J(m_J+1)/2$ and $m_J(m_J-1)/2$ respectively. Blocks labelled by distinct triples $(J,\mu,m)$ are supported on mutually orthogonal subspaces, so the spectrum of $\rhoinv^{\Gamma_S}$ is the union of the individual spectra and no interference occurs.

Each of the $d_J^{\,2}$ blocks associated with a given $J$ therefore contributes $m_J(m_J-1)/2$ eigenvalues equal to $-1/(d\, d_J)$. Summing the absolute values of all negative eigenvalues,
\begin{equation}
    \Ninv = \sum_J d_J^{\,2}  \frac{m_J(m_J-1)}{2}  \frac{1}{d\, d_J} = \frac{1}{2d} \sum_J d_J\, m_J (m_J - 1),
\end{equation}
which is Eq.~\eqref{eq:Ninv_closed}. Eq.~\eqref{eq:multiplicities} is the standard ballot-number formula for the multiplicities.
\end{proof}

If $m_J=1$ for every $J$, as happens for $N\leq2$, each vector $\ket{\Psi^J_{\mu m}}$ in Eq.~\eqref{eq:rhoinv_blocks} is a product vector, and $\rhoinv$ is separable, as stated in Corollary~\ref{cor:threshold}.

In physical terms, the mechanism is the following. Coherences \textit{within} a single irrep are averaged away by the collective dissipation, because the noise acts irreducibly on the magnetic sublevels. Coherences \textit{between distinct copies of the same} irrep, on the other hand, are invisible to the collective generators: they live in the multiplicity space, on which the noise acts trivially. Entanglement can therefore survive only when some representation appears more than once. For $N=2$ the decomposition $\frac{1}{2}\otimes\frac{1}{2} = 1 \oplus 0$ contains each irrep exactly once and the stationary state is necessarily separable, whereas for $N=3$ the two copies of the doublet $J=1/2$ open the first protected channel.

\begin{table}[h!]
\centering
\small
\setlength{\tabcolsep}{5pt}
\begin{tabular}{ccccc}
\hline
$N$ & irreps $d_J^{\,m_J}$ & $\max_J m_J$ & $\Ninv$ & $\Ninv / \mathcal{N}(\rho(0))$ \\
\hline
$2$ & $3^1, 1^1$                           & $1$ & $0$       & $0$ \\
$3$ & $4^1, 2^2$                           & $2$ & $1/4$     & $0.0714$ \\
$4$ & $5^1, 3^3, 1^2$                      & $3$ & $5/8$     & $0.0833$ \\
$5$ & $6^1, 4^4, 2^5$                      & $5$ & $11/8$    & $0.0887$ \\
$6$ & $7^1, 5^5, 3^9, 1^5$                 & $9$ & $21/8$    & $0.0833$ \\
$7$ & $8^1, 6^6, 4^{14}, 2^{14}$           & $14$& $159/32$  & $0.0782$ \\
$8$ & $9^1, 7^7, 5^{20}, 3^{28}, 1^{14}$   & $28$& $1161/128$  & $0.0711$ \\
\hline
\end{tabular}
\caption{Negativity of the stationary state under isotropic collective noise, evaluated via Eq.~\eqref{eq:Ninv_closed} up to $N=8$. In the second column, $d_J^{\,m_J}$ denotes an irrep of dimension $d_J$ appearing with multiplicity $m_J$. The last column gives the surviving fraction, normalized to the initial value $\mathcal{N}(\rho(0)) = (2^N-1)/2$. For $N \leq 5$ the values agree with a direct numerical computation of $\rhoinv$.}
\label{tab:Ninv}
\end{table}

Table~\ref{tab:Ninv} collects the values for systems up to $N=8$ qubits. Two features deserve comment. First, $\Ninv$ grows exponentially with the system size $N$. By evaluating the continuum limit of the ballot numbers $m_J$ via Stirling's approximation, one finds that for large $N$ the sum in Eq.~\eqref{eq:Ninv_closed} is dominated by the small-spin sectors $J \sim \mathcal{O}(\sqrt{N})$, yielding the asymptotic expression
\begin{equation}\label{eq:Ninv_asymptotic}
\Ninv(N) \simeq \frac{2^N}{\pi N} \qquad (N \to \infty).
\end{equation}
This exponential growth reflects the growth of the multiplicity spaces $\mathbb{C}^{m_J}$ as $N$ increases: by the same Stirling estimate the largest multiplicity is $\max_J m_J \simeq 2\sqrt{2/(\pi e)}\, 2^N/N \approx 0.97 \cdot 2^N/N$, attained at $J \simeq \sqrt{N}/2$, which increases the dimension of the noiseless subsystems. Second, the surviving fraction decreases for large $N$: since $\mathcal{N}(\rho(0))=(2^N-1)/2$,
\begin{equation}\label{eq:fraction_asymptotic}
\frac{\Ninv(N)}{\mathcal{N}(\rho(0))} \simeq \frac{2}{\pi N} \qquad (N \to \infty).
\end{equation}
The initial negativity is $2^{-N}$ times the number of pairs of basis vectors, while Eq.~\eqref{eq:Ninv_closed} gives $\Ninv=2^{-N}\sum_J(2J+1)\binom{m_J}{2}$, that is $2^{-N}$ times the number of pairs $\ket{J,m,\alpha}$, $\ket{J,m,\beta}$ with $\alpha\neq\beta$, which the collective noise cannot distinguish. The fraction is then the probability that two different basis vectors form such a pair. For small $N$ these pairs are rare, since they require an irrep appearing at least twice; for large $N$ they are many, but both vectors must lie in the same sector $(J,m)$, and the number of sectors grows with $N$. The two trends produce the maximum at $N=5$ in Table~\ref{tab:Ninv}. Unencoded Bell pairs therefore use the protected sector less and less efficiently as $N$ grows.

\subsection{Example: three qubits}\label{appendix:explicit_basis}
For $N=3$ qubits, the space decomposes as $\mathcal{V}_{J=3/2} \oplus \mathcal{V}_{J=1/2}^{(A)} \oplus \mathcal{V}_{J=1/2}^{(B)}$, and a multiplicity larger than one appears for the first time. With the convention $\sigma_z\ket{1}=\ket{1}$, an adapted basis is given by the quadruplet
\begin{equation}
\begin{split}
\ket{\psi_1} &= \ket{\tfrac32,+\tfrac32}=\ket{111},\\
\ket{\psi_2} &= \ket{\tfrac32,+\tfrac12}=\tfrac{1}{\sqrt3}\left(\ket{110}+\ket{101}+\ket{011}\right),\\
\ket{\psi_3} &=\ket{\tfrac32,-\tfrac12}=\tfrac{1}{\sqrt3}\left(\ket{001}+\ket{010}+\ket{100}\right),\\
\ket{\psi_4} &=\ket{\tfrac32,-\tfrac32}=\ket{000},
\end{split}
\end{equation}
and by the two doublets
\begin{equation}
\begin{split}
\ket{\psi_5} &=\ket{\tfrac12,+\tfrac12,A}=\tfrac{1}{\sqrt2}\left(\ket{011}-\ket{101}\right),\\
\ket{\psi_6} &=\ket{\tfrac12,-\tfrac12,A}=\tfrac{1}{\sqrt2}\left(\ket{010}-\ket{100}\right),\\
\ket{\psi_7} &=\ket{\tfrac12,+\tfrac12,B}=-\tfrac{1}{\sqrt6}\left(2\ket{110}-\ket{101}-\ket{011}\right),\\
\ket{\psi_8} &=\ket{\tfrac12,-\tfrac12,B}=\tfrac{1}{\sqrt6}\left(2\ket{001}-\ket{010}-\ket{100}\right).
\end{split}
\end{equation}
The overall sign of $\ket{\tfrac12,+\tfrac12,B}$ makes the two copies transform identically, so that the intertwiner $O^{(1/2)}_{AB}$ of Eq.~\eqref{eq:intertwiner} commutes with $L_x$ and $L_y$ as well as with $L_z$. Specifically, these operators are defined as:
\begin{equation}
\begin{split}
    & O^{(1/2)}_{AB} = \ket{\psi_5}\bra{\psi_7} + \ket{\psi_6}\bra{\psi_8},\\
    & O^{(1/2)}_{BA} = \ket{\psi_7}\bra{\psi_5} + \ket{\psi_8}\bra{\psi_6},
\end{split}
\end{equation}
and they map a state from copy B to the corresponding state (same $m$) in copy A, and vice versa.

By Eq.~\eqref{eq:commutant_structure}, every stationary block has the form
\begin{equation}\label{eq:form2}
\rho_S^{(kl)} = M^{(kl)}_{3/2}\,P_{3/2} + \sum_{\alpha,\beta\in\{A,B\}} M^{(kl)}_{\alpha\beta}\,O^{(1/2)}_{\alpha\beta}.
\end{equation}
In the basis ordered as above, and dropping the superscript $(kl)$ on the coefficients, $\rho_S^{(kl)}$ is represented by the matrix
\begin{equation}
\setlength{\arraycolsep}{2pt}
\left(\begin{array}{cccc|cccc}
M_{3/2} & 0 & 0 & 0 & 0 & 0 & 0 & 0\\
0 & M_{3/2} & 0 & 0 & 0 & 0 & 0 & 0\\
0 & 0 & M_{3/2} & 0 & 0 & 0 & 0 & 0\\
0 & 0 & 0 & M_{3/2} & 0 & 0 & 0 & 0\\ \hline
0 & 0 & 0 & 0 & M_{AA} & 0 & M_{AB} & 0\\
0 & 0 & 0 & 0 & 0 & M_{AA} & 0 & M_{AB}\\
0 & 0 & 0 & 0 & M_{BA} & 0 & M_{BB} & 0\\
0 & 0 & 0 & 0 & 0 & M_{BA} & 0 & M_{BB}
\end{array}\right).
\end{equation}
The off-diagonal coefficients $M^{(kl)}_{AB}$, $M^{(kl)}_{BA}$ are the coherences between the two copies. These coherences carry the protected entanglement: in Eq.~\eqref{eq:rhoinv_blocks}, each of the $d_{1/2}^{\,2}=4$ blocks with $J=1/2$ contributes one eigenvalue $-1/16$ to $\rhoinv^{\Gamma_S}$, which gives $\Ninv(3)=1/4$.

\section{Effect of the coherent term}\label{sec:ZZ_coupling}

In this appendix we analyze how the coherent term $H_0$ acts on the invariant state $\rhoinv$ of Appendix~\ref{sect:stationary_states}: first the three $ZZ$ couplings of Eqs.~\eqref{eq:HZZ_OBC}--\eqref{eq:HZZ_ALL}, then one-site fields. We quantify the effect through the commutator with $\rhoinv$, measured in trace norm: if $\rhoinv$ evolves under the coherent term alone, its trace distance from the initial state grows as
\begin{equation}\label{eq:trace_speed}
D\big(e^{-iH_{ZZ}t}\,\rhoinv\, e^{iH_{ZZ}t},\ \rhoinv\big)
=\tfrac{1}{2}\big\|[H_{ZZ} \otimes \id_{S'},\, \rhoinv]\big\|_1 \, t + O(t^2),
\end{equation}
so that the commutator norm is twice the initial speed at which the state leaves $\rhoinv$. A Hamiltonian in the algebra $\mathcal{A}$ generated by the $L_j$ commutes with every stationary state of the collective noise; a Hamiltonian outside $\mathcal{A}$ in general does not.

\subsection{Open Boundary Conditions (OBC)}
Under OBC, Eq.~\eqref{eq:HZZ_OBC}, the edge qubits $1$ and $N$ are coupled differently from the bulk, so that $H_{ZZ}^{\text{O}}$ is neither translation nor permutation invariant and does not belong to $\mathcal{A}$. In units of the coupling strength $I$, $\|[H_{ZZ}^{\text{O}} \otimes \id_{S'}, \rhoinv]\|_1 = \sqrt{2} \simeq 1.414$ for $N=3$ and $1 + \sqrt{6}/2 \simeq 2.225$ for $N=4$. In the presence of global noise, $H_{ZZ}^{\text{O}}$ drives the state out of the protected subspaces and exposes it to the dissipation.

\subsection{Periodic Boundary Conditions (PBC)}\label{subsec:PBC}
Closing the chain into a ring, Eq.~\eqref{eq:HZZ_PBC}, removes the edge effects: $H_{ZZ}^{\text{P}}$ is invariant under the cyclic group $C_N$, but in general not under the full permutation group $S_N$. For $N=3$ PBC coincides with the all-to-all coupling, $H_{ZZ}^{\text{P}} = H_{ZZ}^{\text{ALL}}$, so that $[H_{ZZ}^{\text{P}} \otimes \id_{S'}, \rhoinv]=0$. For $N \geq 4$ the nearest-neighbor coupling distinguishes between sites (it couples qubits 1--2 but not 1--3), and for $N=4$ one finds $\|[H_{ZZ}^{\text{P}} \otimes \id_{S'}, \rhoinv]\|_1 = \sqrt{2}$ in units of $I$, against $1+\sqrt{6}/2$ for OBC.

A non-vanishing commutator means that $\rhoinv$ is no longer stationary, so the asymptotic state differs from the one of Proposition~\ref{prop:Ninv}; it does \emph{not} imply that the surviving entanglement vanishes. Integrating the full master equation at $\lambda=0$ shows that OBC and PBC are qualitatively different. Under OBC the asymptotic negativity drops to zero, for $N=3$ as well as for $N=4$, and for $\lambda>0$ the PPT time grows only logarithmically as $\lambda\to0$ (Sec.~\ref{subsec:topology_numerics}). Under PBC the protection is only \emph{partially} degraded: for $N=3$, $\Ninv(3)=1/4$ is fully preserved, while for $N=4$ the asymptotic state differs from $\rhoinv$ and its negativity settles at $3/16 = 0.1875$, against $\Ninv(4) = 5/8$. The state therefore remains NPT and $\tauppt$ stays infinite, although part of the protected entanglement is lost.

\subsection{All-to-all coupling}\label{subsec:all-to-all}
The all-to-all coupling, Eq.~\eqref{eq:HZZ_ALL}, is a function of the collective spin,
\begin{equation}
    H_{ZZ}^{\text{ALL}} = \frac{I}{2} \left( L_z^2 - N \id \right),
\end{equation}
so it belongs to $\mathcal{A}$ and is invariant under all permutations of the qubits. It therefore commutes with every stationary state of the collective noise: in the GLOB limit ($\lambda=0$) the PPT time remains infinite and $\Ninv$ is fully preserved. Among the three geometries, only the all-to-all coupling leaves $\Ninv$ untouched for every $N$: the coherent term is harmless for all-to-all, partially harmful for PBC and destructive for OBC, consistently with the ordering of Eq.~\eqref{eq:topology_ordering_num}.

\subsection{One-site terms}\label{subsec:one_site}
One-site terms,
\begin{equation}\label{eq:H_one_site}
H_0 = \sum_{n=1}^N \sum_{j\in\{x,y,z\}} h_{n,j}\,\sigma_{n,j},
\end{equation}
describe local fields acting on the individual qubits.
\begin{proposition}[One-site fields]\label{prop:one_site}
Let the rates be isotropic, $c_{xn}=c_{yn}=c_{zn}$ and $c_x=c_y=c_z$. (i) Under iLOC noise, any one-site Hamiltonian~\eqref{eq:H_one_site} leaves the negativity unchanged at every time. (ii) Under GLOB or HOM noise, the same holds for a uniform field, $H_0=\sum_j h_j L_j$.
\end{proposition}

\begin{proof}
For each qubit, $\sum_j[\sigma_{n,j},[\sigma_{n,j},\cdot\,]]$ commutes with $[\sigma_{n,k},\cdot\,]$ for every $k$, since it is the Casimir operator of the adjoint action of $SU(2)$ on that qubit; likewise, $\sum_j[L_j,[L_j,\cdot\,]]$ commutes with $[L_k,\cdot\,]$. Hence, in cases (i) and (ii), the dissipator commutes with $-i[H_0,\cdot\,]$, and $\rho(t)=(U_t\otimes\id_{S'})\,\rho_0(t)\,(U_t\otimes\id_{S'})^\dagger$, where $\rho_0(t)$ is the evolution without $H_0$ and $U_t=e^{-iH_0t}$ is a product of single-qubit unitaries. The negativity is invariant under local unitaries, so $\mathcal{N}(\rho(t))=\mathcal{N}(\rho_0(t))$ at every time.
\end{proof}

\section{Projected dynamics, decay rates, and survival bounds}\label{app:metastability}

Throughout this appendix we consider the HOM model with $H_0=0$ and isotropic local rates, and we write $\mathrm{ad}_A(X)=[A,X]$.

\subsection{Local noise on the collective stationary manifold}

We recall that the stationary density matrices of the collective noise on $S$ have the form
\begin{equation}\label{eq:ms-schur-states}
\rho_{ss}^S=\bigoplus_J\frac{\id_{\mathcal V_J}}{2J+1}\otimes\eta_J,\qquad \eta_J\geq0,\qquad \sum_J\Tr\,\eta_J=1 .
\end{equation}
Stationarity thus requires the identity on each irreducible spin factor: an arbitrary state supported in an invariant Hilbert-space sector need not itself be stationary.

The isotropic local dissipator is covariant under simultaneous spin rotations. It therefore commutes with each $\mathrm{ad}_{L_j}$, with the collective dissipator, and with $\mathcal{T}^{(N)}$. For an initial collective stationary state, the collective contribution thus vanishes throughout the evolution, which yields Eq.~\eqref{eq:ms-exact-restriction}. The collective stationary manifold is preserved as a set, although local dissipation can redistribute weight between the sectors $J$.

\subsection{Exact spectrum in the stationary manifold}

Let the local rates be identical, $c_{jn}=c$, and let $\mathcal R_w$ be the Hilbert--Schmidt orthogonal projection onto the Pauli strings with exactly $w$ non-identity factors. The single-site identity $\sum_{j}[\sigma_j,[\sigma_j,\sigma_k]]=8\sigma_k$ implies
\begin{equation}\label{eq:ms-local-weight}
\mathcal{L}_{\text{iLOC}}\mathcal R_w=-8cw\,\mathcal R_w .
\end{equation}
Collective commutators preserve the support of a Pauli string, so that $\mathcal R_w$ also commutes with the collective dissipator and with $\mathcal{T}^{(N)}$. On a fixed support of size $w$, the non-identity single-site operators transform as $w$ spin-$1$ representations, and coupling them gives operators $X_{w,\ell,\nu}$ of angular-momentum rank $\ell$,
\begin{equation}
\frac{1}{4}\sum_{j}\mathrm{ad}^2_{L_j}\,X_{w,\ell,\nu}=\ell(\ell+1)\,X_{w,\ell,\nu},
\end{equation}
where $\nu$ collects the remaining labels. The collective dissipator, with the common rate $c$, is $-4c$ times this Casimir superoperator, as in the tensor-operator treatment of isotropic depolarization~\cite{DenisMartin2022}. The full eigenvalues are therefore
\begin{equation}\label{eq:ms-full-spectrum}
\mu_{w,\ell}=-4c\big[(1-\lambda)\,\ell(\ell+1)+2\lambda w\big].
\end{equation}

The collective stationary space contains only rank-$0$ operators. There is no such operator at weight $w=1$, whereas weight $w=2$ contains
\begin{equation}\label{eq:ms-pair-scalar}
Q_{nn'}=\sum_{j\in\{x,y,z\}}\sigma_{n,j}\sigma_{n',j},\qquad [L_j,Q_{nn'}]=0 .
\end{equation}
It follows that $\mathcal K Q_{nn'}=-16c\,Q_{nn'}$, which proves Eq.~\eqref{eq:ms-slow-time}. Higher scalar weights have rates $8c\lambda w$, with $w=3,\ldots,N$ when those components are present.

For $\lambda>0$, the maximally mixed state is the unique stationary density matrix of $S$. Indeed,
\begin{equation}
-\Tr\big[X^\dagger\mathcal{L}_{\text{iLOC}}(X)\big]=\sum_{n,j}c_{jn}\,\big\|[\sigma_{n,j},X]\big\|_2^2 ,
\end{equation}
so the local kernel contains only operators commuting with every local Pauli matrix, namely multiples of $\id$, and the non-negative collective contribution to the corresponding quadratic form cannot enlarge this kernel.

\subsection{Initial-state and observable dependence}

For $\rho_{ss}^S=\mathcal{T}^{(N)}(\rho_{ss}^S)$, define $\rho_w=\mathcal R_w\rho_{ss}^S$ for $w\geq2$. The weight-$0$ component is the maximally mixed state $\rho_\infty=\id/2^N$, and the weight-$1$ component vanishes. Equations~\eqref{eq:ms-exact-restriction} and~\eqref{eq:ms-local-weight} give the exact expansion
\begin{equation}\label{eq:ms-scalar-evolution}
\rho(t)-\rho_\infty=\sum_{w=2}^N e^{-8c\lambda wt}\rho_w .
\end{equation}
The asymptotic relaxation time is set by the lowest populated weight, $w_{\min}=\min\{w\geq2:\rho_w\neq0\}$:
\begin{equation}\label{eq:ms-state-tail}
\tau_{\mathrm{tail}}=\frac{1}{8c\lambda w_{\min}} .
\end{equation}
Hence Eq.~\eqref{eq:ms-slow-time} applies when $\rho_2\neq0$, while a state without weight-$2$ content relaxes faster. Likewise, for a linear observable $O$,
\begin{equation}\label{eq:ms-observable}
\langle O\rangle_t-\Tr(O\rho_\infty)=\sum_{w=2}^N e^{-8c\lambda wt}\,\Tr(O\rho_w),
\end{equation}
and the measured tail is determined by the smallest weight with a nonzero coefficient; in particular, $\langle Q_{nn'}\rangle_t=e^{-16c\lambda t}\langle Q_{nn'}\rangle_0$. Nonlinear functionals of the state, such as the purity or the negativity, can decay at different rates, but by Eq.~\eqref{eq:ms-scalar-evolution} they remain functions of $\lambda t$ alone. Finally, an exactly collective stationary preparation has no $\ell\geq1$ component, so the polarization branch $\mu_{1,1}=-8c$ of the full gap cannot govern its evolution: its inverse-$\lambda$ lifetime originates from the locally lifted scalar modes of Eq.~\eqref{eq:ms-scalar-evolution}.

\subsection{Separation of time scales and controlled survival}

The smallest rate among non-scalar modes in Eq.~\eqref{eq:ms-full-spectrum} is $g_\perp=8c$, attained at $w=1$, $\ell=1$, while the largest rate within the collective stationary space is $8c\lambda N$ for $N\geq2$. Thus Eq.~\eqref{eq:ms-window} separates the entire scalar cluster from non-scalar relaxation, whereas comparing only $16c\lambda$ with $g_\perp$ identifies the long-lived low-weight correlations but allows high-weight components to change during the collective transient.

For a general initial density matrix $\rho_0$, let $\mathcal Q(X)=\Tr(X)\,\id/2^N$. Orthogonality of the scalar and non-scalar sectors yields
\begin{equation}\label{eq:ms-hs-plateau-bound}
\begin{split}
\|\rho(t)-\mathcal{T}^{(N)}(\rho_0)\|_2^2
\leq{}& e^{-2g_\perp t}\,\|(\mathrm{id}-\mathcal{T}^{(N)})(\rho_0)\|_2^2\\
&+\left(1-e^{-8c\lambda Nt}\right)^2\|(\mathcal{T}^{(N)}-\mathcal Q)(\rho_0)\|_2^2 ,
\end{split}
\end{equation}
which quantifies the initial collective relaxation and the subsequent local drift in Hilbert--Schmidt norm. If only weights up to $w_{\max}<N$ occur in $(\mathcal{T}^{(N)}-\mathcal Q)(\rho_0)$, the second exponential can use $w_{\max}$ in place of $N$.

For a preparation already stationary under the collective dissipator, a direct trace-norm bound avoids dimension-dependent norm conversions. Let $\mathcal P_n(X)=\frac{\id_n}{2}\otimes\Tr_n X$ be the complete depolarization of qubit $n$. Equation~\eqref{eq:ms-local-weight} is equivalent to $\mathcal{L}_{\text{iLOC}}=8c\sum_n(\mathcal P_n-\mathrm{id})$, and the commuting single-site channels give
\begin{equation}
e^{\lambda t\mathcal{L}_{\text{iLOC}}}=\prod_n\left[q\,\mathrm{id}+(1-q)\mathcal P_n\right],\qquad q=e^{-8c\lambda t}.
\end{equation}
The identity-channel term has weight $q^N$, and the remaining terms form a completely positive trace-preserving channel after normalization. Consequently,
\begin{equation}\label{eq:ms-trace-survival}
\|\rho(t)-\rho_{ss}^S\|_1\leq2\left(1-e^{-8c\lambda Nt}\right)\leq16c\lambda Nt .
\end{equation}
This is a uniform sufficient bound on the survival of the full initial profile, not an estimate of every state's asymptotic tail. With the normalization of Appendix~\ref{appendix:calibration}, $c=1/(6N)$, slow variation is guaranteed for $\lambda t\ll3/4$, whereas the generic late tail has time $3N/(8\lambda)$: the two describe different aspects of a generally multiexponential relaxation.

Finally, an inverse-$\lambda$ lifetime alone does not establish a metastable plateau, since Eq.~\eqref{eq:ms-scalar-evolution} has this scaling even when the scalar and non-scalar rates are not well separated. A metastability claim additionally requires the separation of Eq.~\eqref{eq:ms-window}, or a state-specific version justified by the modes actually populated.

\end{document}